\documentclass[11pt,a4paper]{article}
\usepackage[a4paper,margin=22mm]{geometry}
\usepackage[T1]{fontenc}
\usepackage[hidelinks]{hyperref}
\usepackage{graphicx}
\usepackage{color,array}
\usepackage{tabu}
\usepackage{multirow}
\usepackage{amsmath,amssymb,amsfonts}
\usepackage{amsthm}
\usepackage{mathtools}
\usepackage{makecell}
\usepackage{xcolor}
\usepackage{paralist}
\usepackage{booktabs}
\usepackage{caption}
\usepackage{subcaption}
\usepackage{float}
\usepackage{placeins}
\usepackage{wrapfig}
\usepackage[figuresright]{rotating}
\usepackage{import}
\usepackage{siunitx}
\usepackage{microtype}
\graphicspath{{Figures/}}
\begin{document}
\hypersetup{
pdftitle={From Cells to Systems: Understanding Microwave-to-Terahertz Technologies in Biomedicine},
pdfauthor={Andreas Prokscha, Svenja N. Kobel, Ali Alhaj Abbas, Hamadi Sadkaoui, Samar Elmaadawy, Yamen Zantah, Tim Zauber, Sabisan Santhakumaran, Patrick Wallrath, Anna Bischof, Gina K. Goebel, Maria A. Gonzalez-Huici, Christian Wiede, Daniel Hofmann, Marcel Andree, Ullrich R. Pfeiffer, Karsten Seidl, Elsa A. Kirchner, Daniel Erni, Thomas Kaiser},
pdfsubject={Preprint},
pdfkeywords={Bioelectromagnetics, biomedical sensing, dielectric characterization, electromagnetic tissue modeling, in-body communications, terahertz}
}
\begin{center}
{\LARGE\bfseries From Cells to Systems: Understanding Microwave-to-Terahertz Technologies in Biomedicine\par}
\vspace{0.8em}
{\large
Andreas Prokscha$^{1,*}$, Svenja N. Kobel$^{2}$, Ali Alhaj Abbas$^{3}$, Hamadi Sadkaoui$^{4}$\\[2pt]
Samar Elmaadawy$^{1,5}$, Yamen Zantah$^{1}$, Tim Zauber$^{6}$, Sabisan Santhakumaran$^{7}$\\[2pt]
Patrick Wallrath$^{8,9}$, Anna Bischof$^{8}$, Gina K. Goebel$^{10}$, Maria A. Gonzalez-Huici$^{8}$\\[2pt]
Christian Wiede$^{2}$, Daniel Hofmann$^{4}$, Marcel Andree$^{4}$, Ullrich R. Pfeiffer$^{4}$\\[2pt]
Karsten Seidl$^{2,11}$, Elsa A. Kirchner$^{7,12}$, Daniel Erni$^{13}$, Thomas Kaiser$^{1}$\par}
\vspace{0.65em}
{\footnotesize
\textsuperscript{1} Institute of Digital Signal Processing (DSV), University of Duisburg-Essen (UDE), D-47057 Duisburg, Germany\\[0.4pt]
\textsuperscript{2} Fraunhofer Institute for Microelectronic Circuits and Systems (IMS), D-47057 Duisburg, Germany\\[0.4pt]
\textsuperscript{3} Interdisciplinary Research Center for Communication Systems and Sensing, King Fahd University of Petroleum \& Minerals (KFUPM), SA-31261 Dhahran, Saudi Arabia\\[0.4pt]
\textsuperscript{4} Institute for High-Frequency and Communication Technology (IHCT), University of Wuppertal, D-42119 Wuppertal, Germany\\[0.4pt]
\textsuperscript{5} Department of Electrical and Computer Engineering, Northeastern University, MA-02115 Boston, USA\\[0.4pt]
\textsuperscript{6} Chair of Communication Systems (NTS), University of Duisburg-Essen, D-47057 Duisburg, Germany\\[0.4pt]
\textsuperscript{7} Institute of Medical Technology Systems, University of Duisburg-Essen (UDE), D-47057 Duisburg, Germany\\[0.4pt]
\textsuperscript{8} Fraunhofer Institute for High Frequency Physics and Radar Techniques (FHR), D-53343 Wachtberg, Germany\\[0.4pt]
\textsuperscript{9} Institute for Integrated Systems, Ruhr University Bochum, D-44801 Bochum, Germany\\[0.4pt]
\textsuperscript{10} Social Psychology: Media and Communication, University of Duisburg-Essen, D-47057 Duisburg, Germany\\[0.4pt]
\textsuperscript{11} Department of Electrical Components and Circuits, University of Duisburg-Essen (UDE), D-47057 Duisburg, Germany\\[0.4pt]
\textsuperscript{12} Robotics Innovation Center (RIC), German Research Center for Artificial Intelligence (DFKI), D-28359 Bremen, Germany\\[0.4pt]
\textsuperscript{13} General and Theoretical Electrical Engineering (ATE), Faculty of Engineering, University of Duisburg-Essen, and Center for Nanointegration Duisburg-Essen (CENIDE), D-47048 Duisburg, Germany\par}
\vspace{0.45em}
{\small $^{*}$Corresponding author: Andreas Prokscha (\href{mailto:andreas.prokscha@uni-due.de}{andreas.prokscha@uni-due.de})\par}
\vspace{0.7em}
{\small\bfseries Preprint\par}
\end{center}
\vspace{0.45em}

\begin{abstract}
Electromagnetic (EM) technologies spanning microwave, millimeter-wave, and terahertz (THz) frequencies offer opportunities for biomedical sensing, diagnostics, and wireless communication with and within the human body. Through representative applications, this tutorial examines how the physiological question determines the EM observable of interest and guides the choice of physical model, sensor configuration, and validation strategy. Contactless vital sign monitoring illustrates how surface motion affects radar echoes. For localized muscle sensing, electrophysiological and optical measurements provide complementary reference methods for characterizing muscle activation and tissue deformation. Cellular and layered tissue models connect microscopic heterogeneity and frequency-dependent dielectric properties to EM propagation and energy absorption. Plane-wave analysis distinguishes the power reaching a given depth from the attenuation of a returning echo. Integrated THz near-field sensors illustrate how field confinement enables local dielectric measurements but also introduces a trade-off between sensitivity and protection of the sensing surface. Tissue absorption also reduces the power available at the receiver for implanted sensors and contributes to local heating. Beyond these physical constraints, studies of prospective users explore how understanding and trust relate to technology acceptance. Together, these perspectives highlight the importance of connecting EM measurements with their physical and physiological origins for the development of biomedical technologies.
\end{abstract}

\noindent\textbf{Keywords:} BiCMOS integrated circuits, bioelectromagnetics, biocompatible coatings, biomedical sensing, dielectric characterization, electromagnetic tissue modeling, in-body communications, millimeter-wave, near-field sensing, radar, technology acceptance, terahertz.
\vspace{0.8em}

\section{INTRODUCTION}
\label{sec:Intro}

What can an electromagnetic (EM) measurement reveal about the human body? A subtle displacement of the chest wall can change the phase of a radar echo~\cite{Lin1975Respiration,Mikhelson2011}, variations in tissue composition can modify the response of a near-field sensor, and an implanted device must communicate through an absorbing biological environment. In biomedical sensing, a change in the measured signal does not necessarily originate from a physiological process, since the measurement geometry and sensor coupling can also influence the response. In implantable communication systems, the tissue itself forms part of the propagation path. Both applications therefore require an understanding of EM interactions with biological tissue at the spatial scales relevant to the measurement or communication link. Measurements of skin hydration at terahertz (THz) frequencies provide a practical example of this problem. The sensitivity of THz waves to tissue water content makes them attractive for characterizing superficial skin layers~\cite{Agarwal2026THzSkin}. However, the measured response also depends on the conditions under which the tissue is examined. In measurements on the human forearm, for example, increasing the contact pressure against a quartz window reduced the peak-to-peak amplitude of the processed reflection signal~\cite{Wang2018SkinPressure}. Thus, contact pressure must be taken into account when interpreting changes in the THz response in terms of skin hydration. For implantable sensors, the surrounding tissue plays a dual role: it influences the local sensing response and the propagation of the transmitted signal toward an external receiver~\cite{Chiao2023Medicine,Skos2026}.

The foundations of bioelectromagnetics have evolved over several decades through complementary advances in tissue characterization, computational modeling, and measurement technology. Previous work on the electrical properties of biological tissues and cell suspensions~\cite{Schwan1957} provided insight into the underlying polarization mechanisms and laid the foundation for broadband dielectric models describing the frequency-dependent response of biological tissues~\cite{Gabriel1996}. In parallel, the sensitivity of microwave reflections to small displacements enabled noninvasive respiratory monitoring~\cite{Lin1975Respiration}. At THz frequencies, differences in the temporal shape of pulses reflected from basal cell carcinoma and normal skin demonstrated the potential of reflection imaging for tissue characterization~\cite{Woodward2002THzSkin}. Progress in THz instrumentation has since broadened the range of biomedical applications~\cite{Sun2017THzBiomedical}, while the integration of THz sensors into semiconductor technologies has made it possible to investigate local dielectric properties with micrometer-scale spatial resolution~\cite{Hillger2019Silicon,Sadkaoui2026Imager}. These developments raise the question of how much anatomical and cellular detail is needed to interpret an EM measurement. The dielectric properties and arrangement of the cellular and subcellular structures influence the distribution of EM fields and the absorbed energy within individual cells. Across tissue layers, wave propagation is governed by dielectric dispersion, anatomical geometry, and reflections at tissue interfaces. How these interactions manifest themselves in observable quantities also depends on field confinement, antenna coupling, measurement geometry, and signal processing. Whether biological tissue can be represented by an effective medium or requires an explicit description of its microstructure therefore depends on the operating frequency, dielectric contrast, anatomical structure, and EM observable of interest. For example, a layered description can relate the THz reflection from the skin to its depth-dependent water content~\cite{Wang2021Skin}, whereas predicting the distribution of absorbed power within a cell may require explicit representations of its membrane and intracellular compartments~\cite{Jerbic2023Subcellular}. Illumination conditions also guide this choice, particularly for focused THz beams with spatially varying field amplitudes and curved wavefronts~\cite{Sheikh2023THzMeasurements}. Previous reviews have documented the breadth of microwave applications in medicine, including physiological monitoring, implantable devices, wireless power transfer, and therapeutic technologies~\cite{Chiao2023Medicine}. Complementary investigations have examined millimeter-wave (mmWave) interactions with the human body across macroscopic and microscopic scales~\cite{Sacco2024MacroMicro}. Building upon these perspectives, this tutorial examines how EM measurements at different spatial scales can be interpreted in terms of the underlying physiological processes and tissue interactions. For example, a radar phase shift measured at the forearm may arise from local skin deformation during muscle contraction or from motion of the entire arm. Distinguishing these contributions remains a challenge in localized muscle sensing. Independent measurements of electrical muscle activity and mechanical deformation provide complementary information for investigating the origin of the radar response. The examples considered throughout this tutorial therefore address a common question: which EM quantities provide information about the physiological process of interest, and what physical models and reference measurements are needed to support their interpretation?

To connect biomedical applications with their underlying physical principles, the tutorial begins at the system level with contactless vital sign monitoring and the detection of physiological motion, progressing from respiratory motion to the development of independent reference methods for localized muscle sensing (Section~\ref{sec:free-space_v1}). These measurement challenges motivate a closer examination of dielectric tissue properties, cellular structure, and EM energy transport (Section~\ref{sec:local}). Within this context, interfacial reflection, absorption, and depth-dependent attenuation are examined alongside integrated THz near-field sensing, where field confinement and protective coatings influence the sensitivity to local dielectric contrast. Extending sensing and communication into the body introduces additional considerations regarding signal attenuation, energy deposition, and tissue heating (Section~\ref{sec:implants}). Alongside their technical capabilities, the practical adoption of biomedical EM technologies depends on how prospective users understand their operation, perceived benefits, and potential limitations (Section~\ref{sec:technology_acceptance}). The tutorial concludes by identifying opportunities for experimental validation and future interdisciplinary research (Section~\ref{sec:conclusion_outlook}).

\section{Contactless Free-Space Applications: Vital Sign and Muscle Sensing}
\label{sec:free-space_v1}

Vital sign monitoring provides insights into a person’s current physiological state and enables early detection of physiological changes~\cite{Brekke2019}. While wearable monitors are already part of daily life for many people, measurement methods that require no direct physical contact are also the subject of intensive research~\cite{Kebe2020,McDuff2023,Elgendi2026}. Such methods serve people who cannot or do not wish to wear monitoring devices, as well as specific applications such as life sign detection in disaster situations or vital sign monitoring of drivers in vehicles.

\subsection{How can electromagnetic waves be used for the detection of vital signs?}
Vital sign detection using EM waves primarily relies on two closely related mechanisms. The first involves tracking small movements of the body's surface caused by breathing and cardiac activity. The second relies on changes in the EM properties of superficial tissue, for example, due to fluctuations in blood volume with each heartbeat. Camera-based measurements in the near-infrared (NIR) and visible light ranges represent an optical approach to contactless vital sign monitoring based on the interaction of blood with light. With every cardiac cycle, changes in blood volume in the uppermost skin layers cause variations in the absorption and reflection of light, resulting in small variations in brightness and color that the camera can detect. Various signal processing methods allow the extraction of the remote photoplethysmography (rPPG) signal, also commonly referred to as imaging photoplethysmography (iPPG), from which various vital signs such as heart rate can be determined~\cite{McDuff2023,Elgendi2026}. Alternatively, heart rate can be estimated based on the micro-movements of the head caused by cardiac activity, known as ballistocardiography (BCG)~\cite{McDuff2023}. Respiration rate can be estimated by analyzing modulations of the pulse signal or by tracking chest movement~\cite{McDuff2023,Tarassenko2014}. Current research focuses on deriving additional physiological information from rPPG signals. For example, Fraunhofer IMS investigates the estimation of blood pressure~\cite{Wuerich2024} and the assessment of spatial blood-perfusion maps from video recordings~\cite{Kobel2024,Tauber2025}, among other approaches.

In the microwave, mmWave, and THz ranges, radar offers a complementary means of detecting physiological parameters such as respiration and heart rate by analyzing the modulation of signals reflected by the human body. Respiration and cardiac activity cause displacements of the body surface, which alter the path length of the reflected wave. Different types of radar are used for the measurements, including continuous-wave (CW), pulsed, frequency-modulated continuous-wave (FMCW), and stepped-frequency continuous-wave (SFCW)~\cite{Kebe2020}. Most studies focus on radar systems operating at microwave and mmWave frequencies. An increase in the operating frequency toward the THz range may provide new possibilities for vital sign measurements. The shorter wavelength increases phase sensitivity to small movements of the body surface, while broader available bandwidths improve range resolution. At the same time, the interaction of THz radiation with tissue becomes increasingly relevant. In contrast to camera-based methods, a direct view of the skin is not always necessary, since THz radiation can penetrate certain common textiles, depending on the operating frequency and material properties~\cite{Prokscha2024Fabric}. Studies have demonstrated the feasibility of measuring vital signs in the sub-THz and THz ranges. Analogous to rPPG in the NIR and visible light ranges, THz wave plethysmography (TPG) was presented as a method for measuring heart rate through interactions between THz waves and blood~\cite{Rong2022}. Most other studies derive vital signs from the motion of the thorax, and focus on the phase of the reflected signal, which is highly sensitive to sub-millimeter displacements at these short wavelengths. Examples include CW measurements with direct phase evaluation~\cite{Petkie2008}, frequency sweeps combining phase information across frequency points~\cite{HoogAntink2023}, and sweep measurements in which the phase is extracted from individual range bins~\cite{Antolinos2020}. As part of the terahertz.NRW project, an amplitude-based method for measuring respiration rate was presented~\cite{Kobel2025}. The method exploits the wide available bandwidth at THz frequencies and the resulting finer range resolution compared with the microwave range. Respiration rate is derived from chest movement by tracking the distance of the strongest reflection in the range profiles obtained from successive frequency sweeps.

\begin{figure}[!htb]
    \centering
    \includegraphics[width=0.86\linewidth]{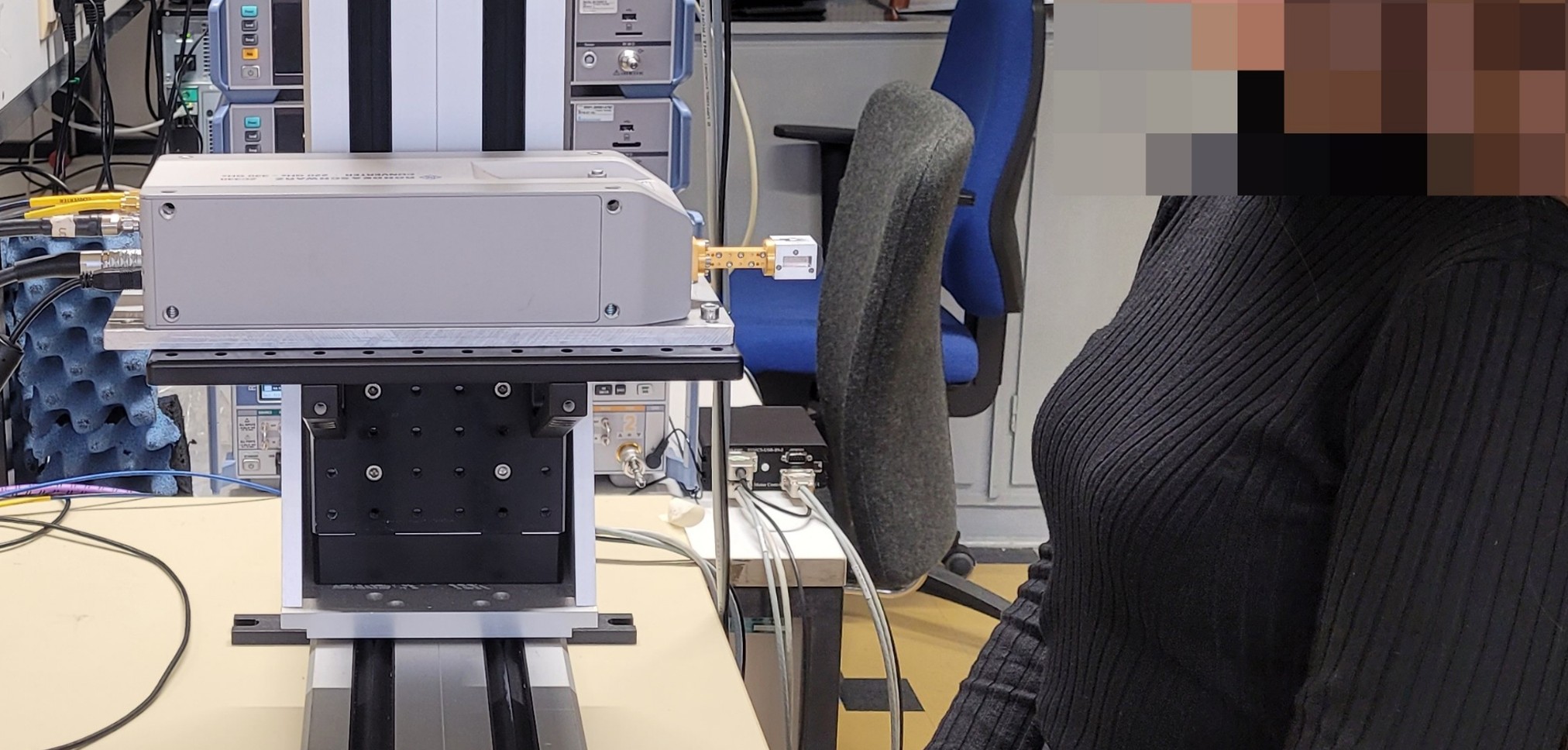}
    \caption{Photograph of the experimental setup used for the measurements reported in~\cite{Kobel2025, Kobel2026}, showing the VNA extension module with a horn antenna oriented toward the subject’s chest.}
    \label{fig:vital_sign_1}
\end{figure}

The results of this amplitude-based method were quantitatively compared with a phase-based evaluation method using identical measurements in three different THz bands from 220~GHz to 1~THz~\cite{Kobel2026}. The phase-based method calculates phase velocities and extracts the respiration signal via a trimmed-mean approach based on~\cite{HoogAntink2023}. As shown in Fig.~\ref{fig:vital_sign_1}, the measurement setup consists of a vector network analyzer (VNA) equipped with a frequency-extension module and a horn antenna, enabling measurements in the THz frequency range. In total, 18 measurements of a seated subject were performed across all frequency bands, half of them with and half without clothing. Accelerometer data from a chest belt served as the reference. The results, summarized in Table~\ref{tab:vital_sign_mae}, show that in the lowest (220 to 330~GHz) and the middle (325 to 500~GHz) investigated frequency bands, both methods were able to detect the respiration rate, with a mean absolute error (MAE) from 0.34 to 2.67~respirations per minute (rpm). The relative accuracy of the two methods differed between these bands. Increasing frequency was associated with more interference in the amplitude-derived signal. In the mid-frequency band, a single measurement showed an elevated error that increased the overall error because a stronger signal component at a higher frequency was mistaken for the respiration rate. The phase-based method, in contrast, appeared to take advantage of the higher frequencies in these measurements. In the highest frequency band, from 800~GHz to 1~THz, the phase noise caused by the hardware of the setup used in this study prevented both methods from reliably determining the respiration rate, with MAEs of 7.08~rpm for the amplitude-based method and 16.61~rpm for the phase-based method. These results show that the operating frequency and the signal processing should be selected in a coordinated manner, taking the stability of the hardware into account. In this dataset, ordinary clothing in the beam path did not preclude accurate measurements in the lower two frequency bands. To address the small sample size and assess generalizability across different body types and breathing behavior, more diverse measurements are currently being studied.

\begin{table}[!h]
\caption{MAE in respirations per minute (rpm) of the amplitude-based and phase-based methods for the three frequency bands used~\cite{Kobel2026}.}
\label{tab:vital_sign_mae}
\centering
\scriptsize
\renewcommand{\arraystretch}{1.15}
\begin{tabular}{|l|c|c|}
\hline
\textbf{Frequency Band} & \textbf{MAE (Amplitude-Based)} & \textbf{MAE (Phase-Based)} \\
\hline
220--330 GHz  & $0.34 \,\mathrm{rpm}$  & $1.72 \,\mathrm{rpm}$ \\
325--500 GHz  & $2.67 \,\mathrm{rpm}$  & $0.35 \,\mathrm{rpm}$ \\
800--1000 GHz & $7.08 \,\mathrm{rpm}$  & $16.61\,\mathrm{rpm}$ \\
\hline
\end{tabular}
\end{table}

\begin{figure*}[!tb]
\centering
\begin{subfigure}[b]{0.29\textwidth}
\centering
\includegraphics[width=\linewidth,height=4.4cm,keepaspectratio]{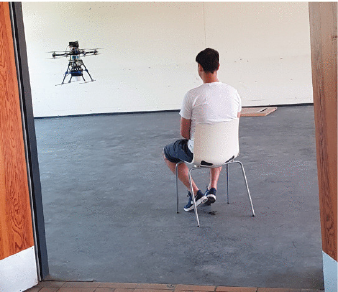}
\caption{}
\label{fig:vital_uav_setup}
\end{subfigure}\hfill
\begin{subfigure}[b]{0.31\textwidth}
\centering
\includegraphics[trim=0bp 0bp 473bp 0bp,clip,width=\linewidth,height=4.4cm,keepaspectratio]{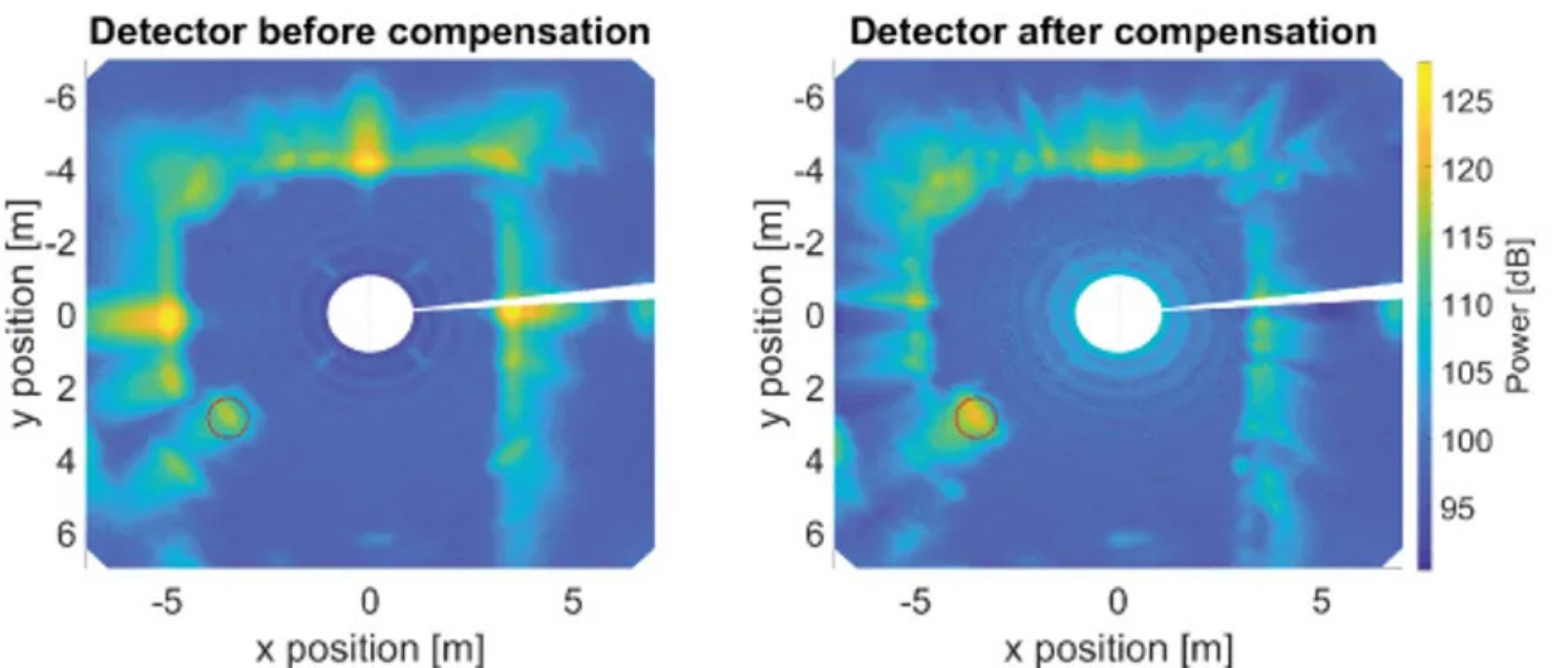}
\caption{}
\label{fig:vital_uav_before}
\end{subfigure}\hfill
\begin{subfigure}[b]{0.36\textwidth}
\centering
\includegraphics[trim=414bp 0bp 0bp 0bp,clip,width=\linewidth,height=4.4cm,keepaspectratio]{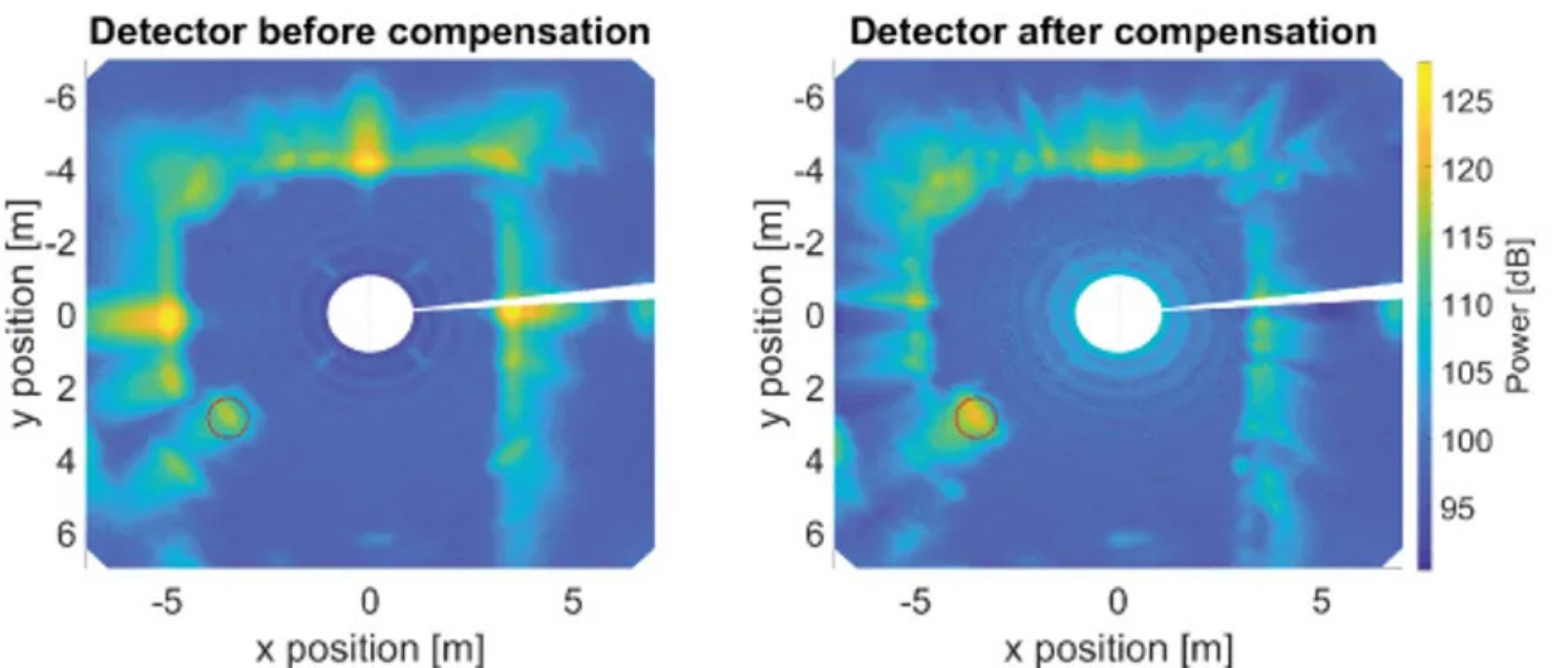}
\caption{}
\label{fig:vital_uav_after}
\end{subfigure}
\caption{UAV-based radar measurements for contactless physiological monitoring. (a) Experimental measurement scenario. (b) Radar detector output before motion compensation. (c) Radar detector output after motion compensation. The circles indicate the position of the subject. Adapted from~\cite{Stockel2024}.}
\label{fig:vital_uav}
\end{figure*}

Overall, current research lacks large annotated radar datasets covering different frequency ranges, individuals, body positions, movements, and measurement geometries. Reference measurements using electrocardiography (ECG), photoplethysmography (PPG), or respiration sensors can be used to evaluate the radar measurements and to train data-driven algorithms. In particular, a combination of physical models, radar signal processing, and machine-learning methods could be used to distinguish physiological information from movement and other disturbances. Future work should also investigate whether THz systems can complement information on small mechanical movements with changes in the EM properties of superficial tissue. A separate challenge is that current investigations are largely focused on resting conditions. Movements of either the subject or the radar sensor can severely corrupt the vital sign signal and make reliable estimation difficult. For example, recent research at Fraunhofer FHR has investigated radar-based methods for contactless vital-sign monitoring at microwave and mmWave frequencies under challenging conditions. These applications include the detection of life signs in disaster situations and driver vital-sign monitoring in vehicles. Given the challenges posed by unwanted motion in such scenarios, existing radar-based compensation techniques provide a starting point for extending robust vital-sign estimation to THz frequencies. One approach uses a multiple-input multiple-output (MIMO) radar to cluster spatially resolved measurements belonging to the same person and fuse their phase signals using a Kalman filter with a harmonic oscillator model~\cite{Stockel2023}. The results show that vital signs can be measured despite subject motion or corrupted individual measurements, illustrating how the spatial information available from a MIMO radar can improve the robustness of vital sign estimation. For mobile radar systems, motion of the sensor itself must also be considered~\cite{Stockel2024}. The proposed system combines motion estimation and compensation with tracking and clustering to detect people from a moving unmanned aerial vehicle (UAV). Bayesian target selection then discriminates between persons and other objects, enabling the extraction of the respiration signal from the radar measurements. The results show good agreement with the reference respiration signal and a relative respiration rate error of 1.33\% in the reported experiment. Although the application considered in this work is the detection of people in collapsed buildings, the results demonstrate that vital sign measurements can also be performed using a moving radar platform. Figure~\ref{fig:vital_uav} illustrates the effect of motion compensation.

\begin{figure}[!htb]
\centering
\begin{subfigure}[t]{0.98\linewidth}
\centering
\includegraphics[trim=0bp 370bp 0bp 0bp,clip,width=\linewidth]{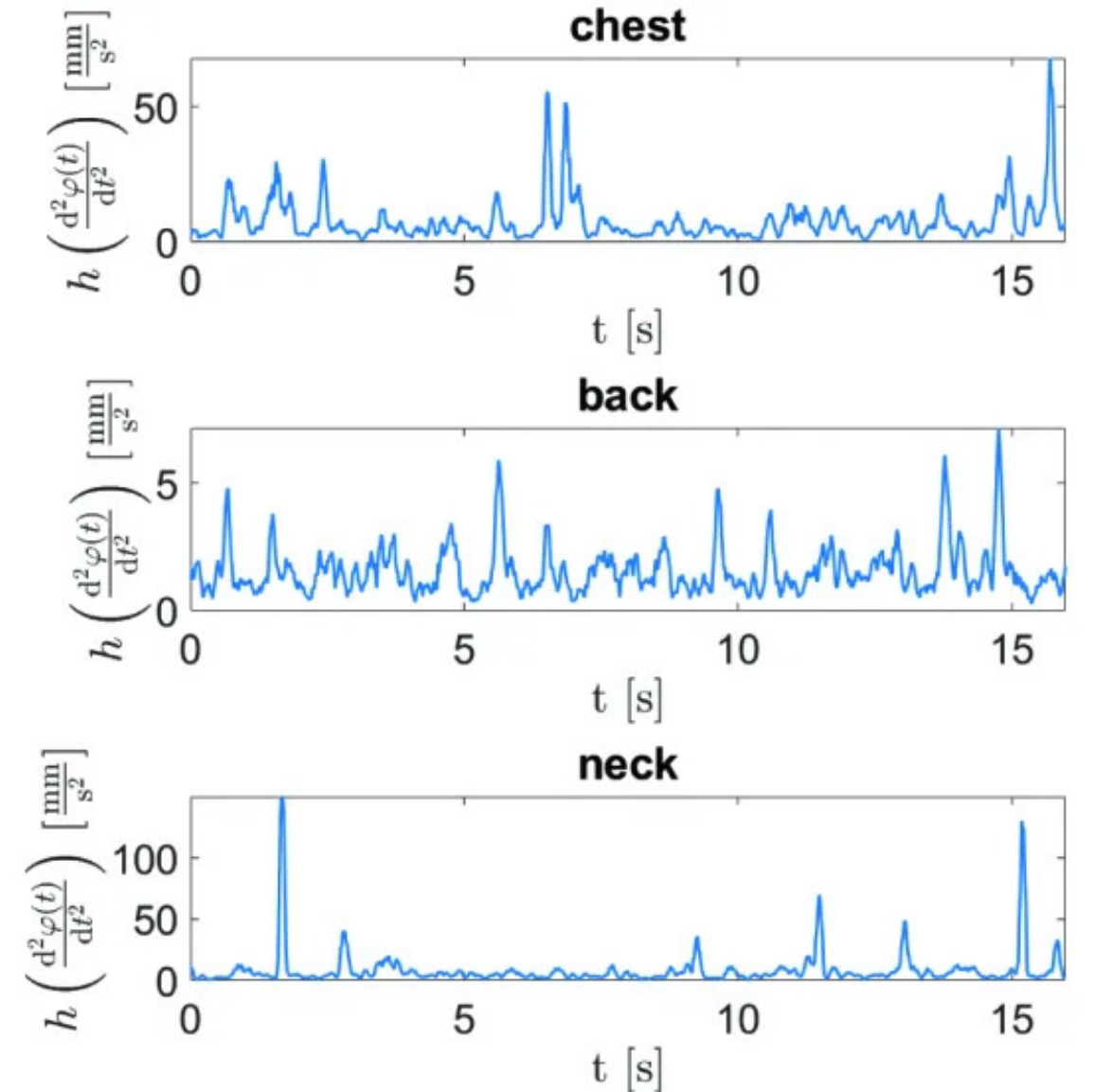}
\caption{}
\label{fig:vital_vehicle_chest}
\end{subfigure}\par
\begin{subfigure}[t]{0.98\linewidth}
\centering
\includegraphics[trim=0bp 183bp 0bp 183bp,clip,width=\linewidth]{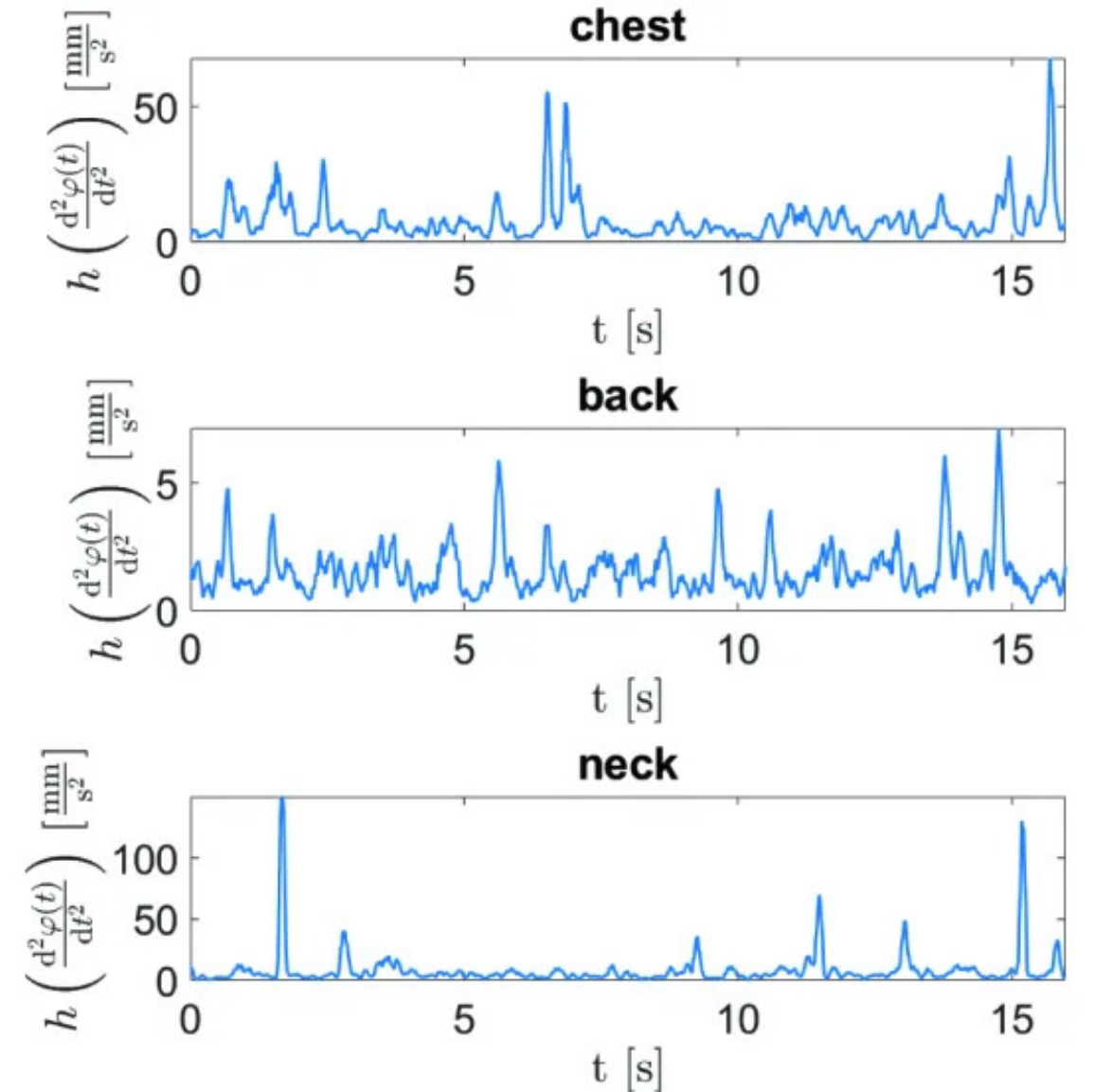}
\caption{}
\label{fig:vital_vehicle_back}
\end{subfigure}\par
\begin{subfigure}[t]{0.98\linewidth}
\centering
\includegraphics[trim=0bp 0bp 0bp 370bp,clip,width=\linewidth]{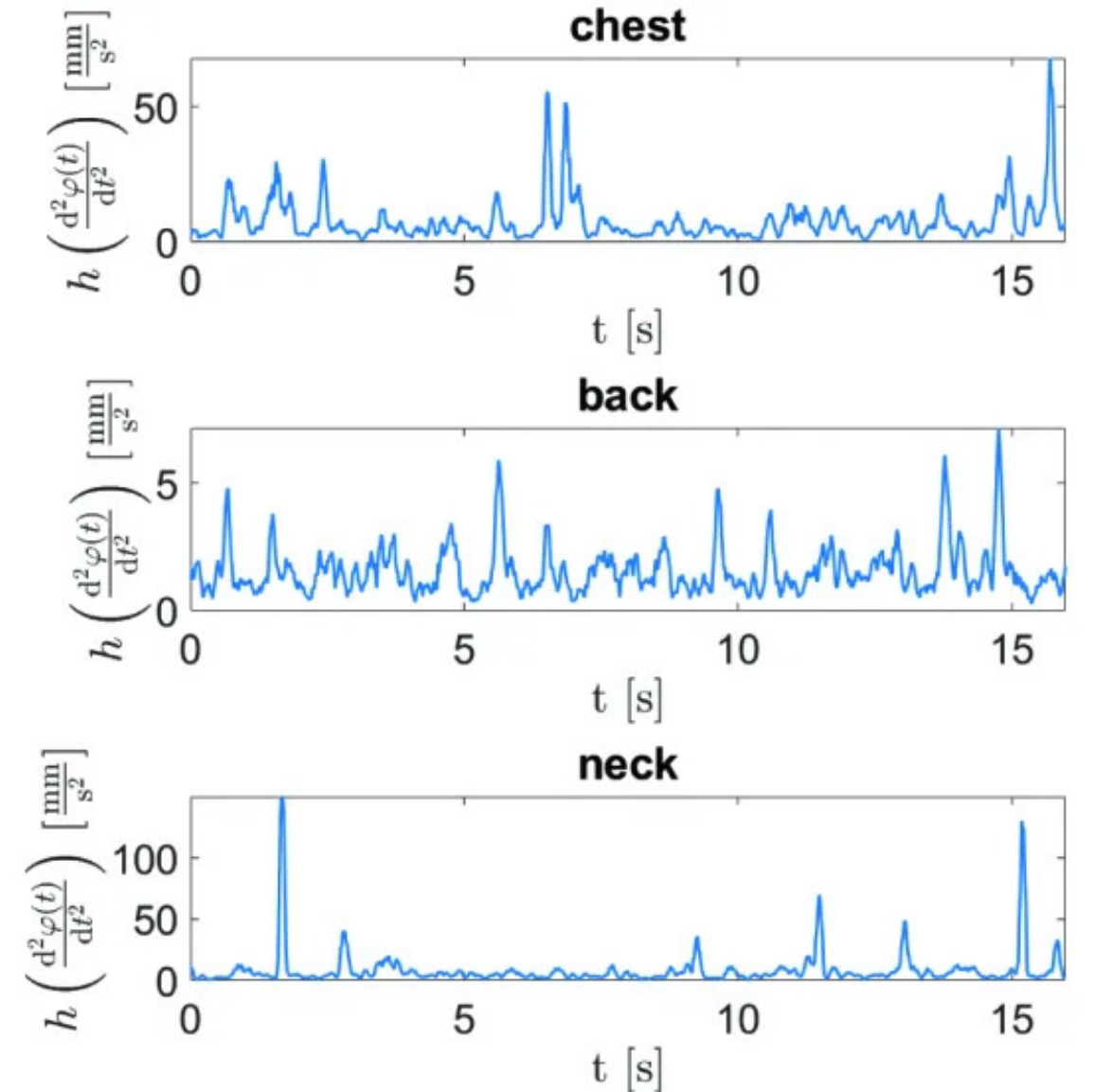}
\caption{}
\label{fig:vital_vehicle_neck}
\end{subfigure}
\caption{Preprocessed radar signals recorded during driving for three sensor positions relative to the driver: (a) chest, (b) back, and (c) neck. Adapted from~\cite{Stockel2025}.}
\label{fig:vital_vehicle}
\end{figure}

Another challenging scenario is the measurement of the heart rate of a person in a moving vehicle. Different mounting positions of the radar sensor were investigated to reduce the influence of driver and vehicle movements ~\cite{Stockel2025}. Based on the measured signal quality and the accuracy of heart rate estimation, mounting the radar in or behind the driver's seat was identified as the most suitable configuration. Figure~\ref{fig:vital_vehicle} compares preprocessed signals for the three mounting positions. To address the remaining uncertainty, an artificial intelligence (AI)-based validity check was proposed to reduce the number of incorrect heart rate estimates in the case of poor signal conditions or large movements of the driver. The proposed approach was validated using ECG measurements and reduced the mean absolute heart rate error from 11.09~beats per minute (bpm) over all test intervals to 8.4~bpm over those classified as valid. Such a validity check is particularly important because radar-based vital sign measurements cannot be considered reliable during all measurement intervals. For practical deployment, estimation accuracy should therefore be assessed together with the proportion of intervals for which reliable estimates can be provided.

Beyond heart rate and respiration rate, radar-based cuffless blood pressure monitoring is an emerging research area, with approaches based on arterial pulse waveform analysis and pulse transit time estimation~\cite{Falconer2026}. THz wave plethysmography~\cite{Rong2022} may offer complementary opportunities for investigating superficial vascular dynamics. The transition from microwave and mmWave radar toward THz frequencies thus offers both increased phase sensitivity to small displacements and the possibility of investigating additional interactions between EM waves and superficial tissue. Combined with improved signal processing, validity assessment, and suitable reference datasets, these effects may enable new approaches to contactless physiological sensing. In particular, the combined exploitation of mechanical and EM tissue responses may open new perspectives for cardiovascular monitoring, including cuffless blood pressure estimation. Systematic validation against established clinical reference methods will be essential to assess the reliability and clinical relevance of such approaches.

\subsection{Radar-Based Detection of Physiological Motion} 
How does the motion of the body surface translate into the measured radar signal? The following principles connect target displacement with the observables used in contactless monitoring. Radar systems operating at mmWave and THz frequencies extract motion using the frequency, delay, or phase of the returned signal. CW radar exploits the Doppler frequency shift associated with target motion. For a monostatic radar at carrier frequency $f_{\mathrm{s}}$, the Doppler shift at nonrelativistic velocities is given by $f_{\mathrm{D}}\simeq 2v_r f_{\mathrm{s}}/c=2v_r/\lambda_0$, where $v_r$ is the radial velocity, positive toward the radar, $c$ is the speed of light in vacuum, and $\lambda_0=c/f_{\mathrm{s}}$ is the free-space wavelength. By contrast, pulsed monostatic radar determines the target range $d$ from the round-trip propagation delay $\tau$ according to $d=c\tau/2$, assuming propagation in air with the free-space propagation speed $c$. Rather than measuring delay directly, FMCW radar encodes range in the frequency difference between the transmitted and received signals. For a stationary target and an increasing linear frequency sweep, the beat frequency is $f_{\mathrm{b}}=S\tau_{\mathrm{D}}=2Sd/c$, where $S=B/T_{\mathrm{c}}$ denotes the chirp slope, $B$ is the sweep bandwidth, $T_{\mathrm{c}}$ is the chirp duration, and $\tau_{\mathrm{D}}$ is the round-trip delay. Target motion introduces an additional Doppler contribution, enabling range and velocity estimation through appropriate processing of successive chirps \cite{Paterniani2023} and \cite{Venon2022}. The practical accuracy of these methods also depends on the hardware used to generate and detect the THz signal. Coherent signals at mmWave and THz frequencies can be generated using electronic or photonic techniques. While electronic approaches typically rely on semiconductor oscillators and frequency multiplication, optical heterodyning offers an alternative route to signal generation. Two optical signals at frequencies $f_1$ and $f_2$ are combined in a photomixer or another suitable nonlinear device to generate a signal at the difference frequency $|f_1-f_2|$. Achievable bandwidth, output power, phase stability, and system integration determine the suitability of each architecture for radar-based motion sensing \cite{Leitenstorfer2023}.

The nominal range resolution $\Delta R=c/(2B)$ characterizes the separation of distinct targets in range for a broadband radar \cite{Li:RadInvSca2005}. Complementary information is available from the phase of a coherent monostatic return. For a radial displacement $\Delta d$ of a stable reflecting interface, the magnitude of the unwrapped phase change is $|\Delta\varphi|=4\pi|\Delta d|/\lambda_0$. Short wavelengths therefore increase sensitivity to motion. Depending on signal-to-noise ratio, phase stability, and target behavior, coherent measurements can detect displacements substantially smaller than the nominal range resolution. Electronic radar implementations illustrate the potential of high-frequency integrated circuitry for imaging and high resolution ranging~\cite{Arbabian2013,Thomas2019}. Submillimeter range resolution can also be achieved with photonic FMCW systems offering bandwidths of several hundred gigahertz and using components such as a uni-traveling-carrier photodiode and a photoconductive antenna~\cite{Kaname2021,Liebermeister2021,Yahng2016}. For physiological monitoring, the relevant displacement sensitivity can be considerably finer than this nominal range resolution~\cite{Kebe2020}. A controlled comparison of two reflectors following the same trajectory helps isolate how target properties affect radar-based distance estimation.

\begin{figure}[!htb]
\centering
\vspace{0pt}
\includegraphics[width=0.80\linewidth]{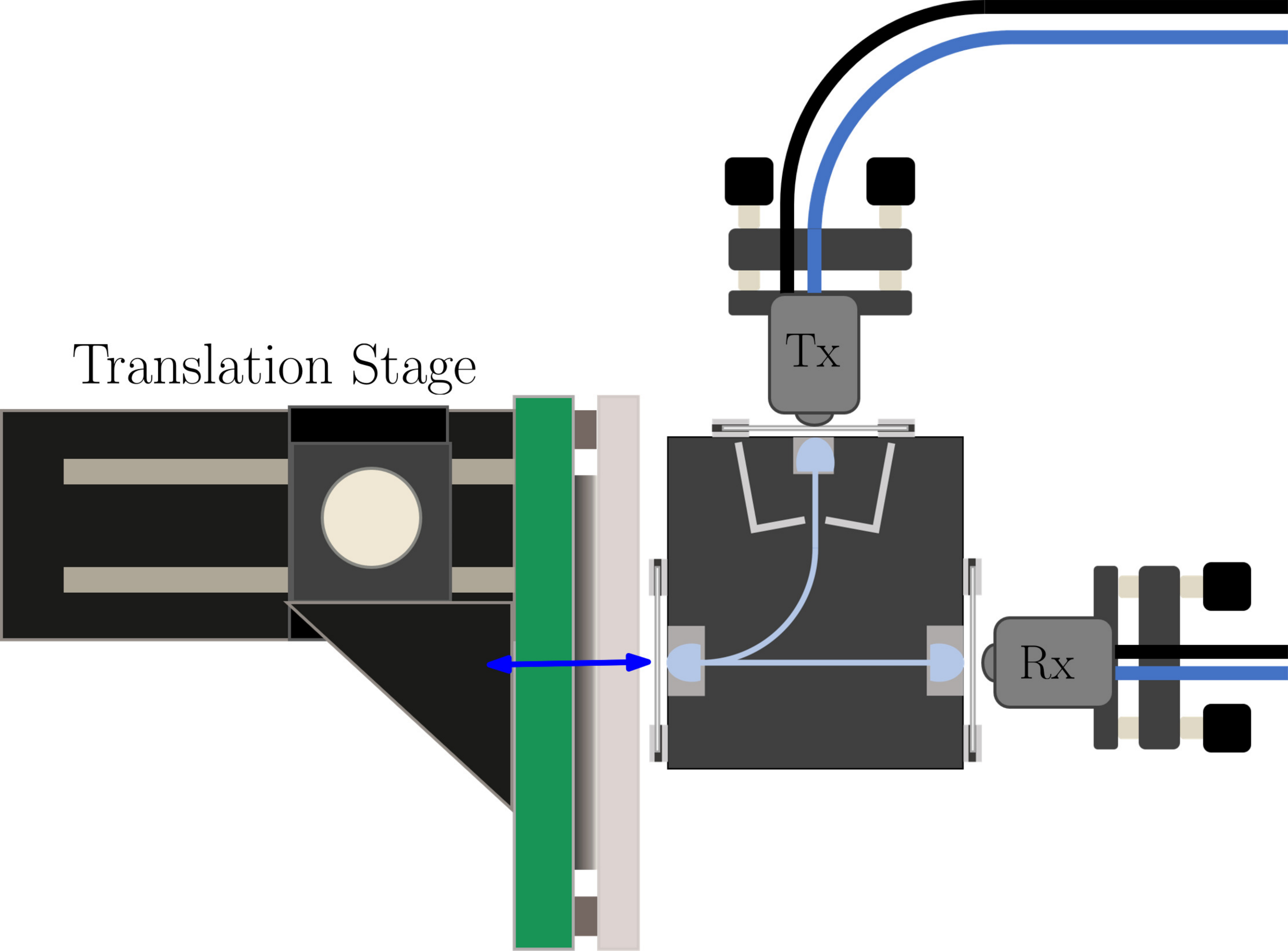}
\caption{Illustration of the relative distance measurement (RDM) setup. The sample is fixed between a green and a white frame, whose position is controlled by a translation stage.}\label{fig:RDM_MP_a}
\end{figure}

\begin{figure*}[!htb]
\centering
\begin{subfigure}[t]{0.42\textwidth}
\vspace{0pt}
\centering
\includegraphics[width=\linewidth]{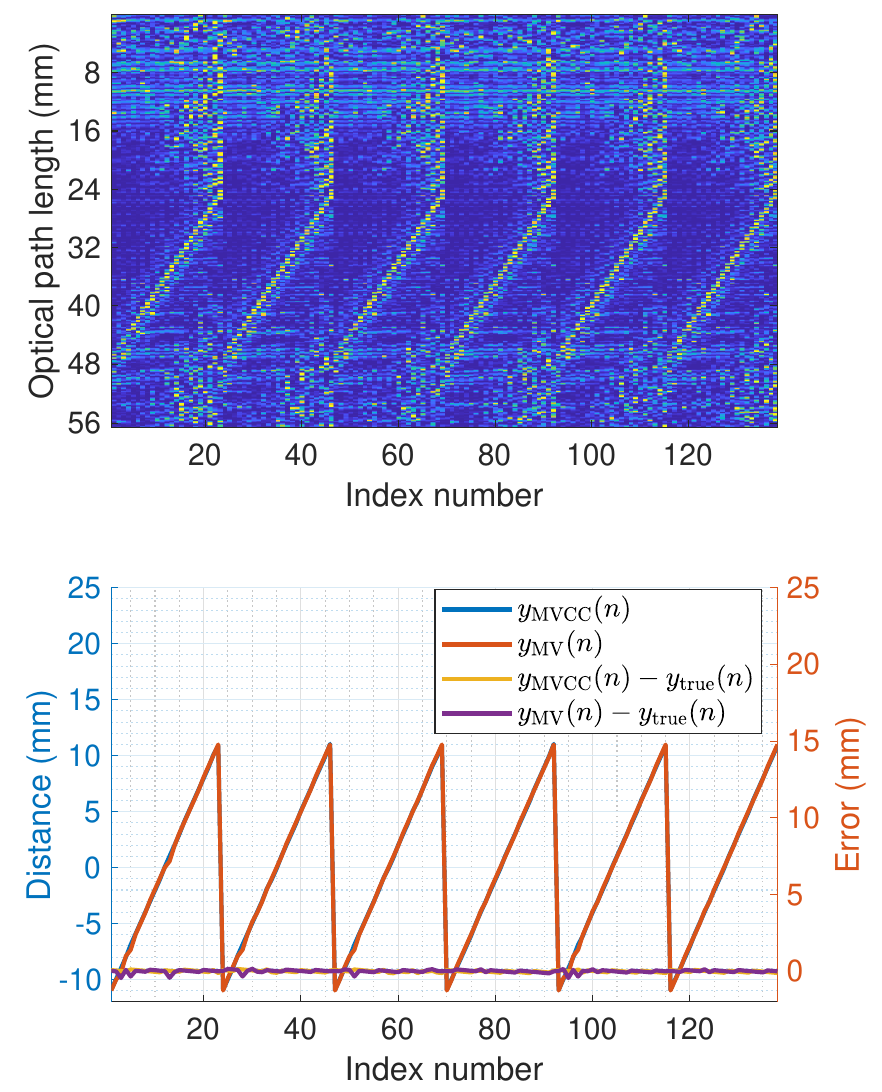}
\caption{RDM of a metal plate. Its position can be visually tracked by following the power peak in the radargram. For this target, MV yields a lower RMSE than MVCC.}\label{fig:RDM_MP_b}
\end{subfigure}\hfill
\begin{subfigure}[t]{0.42\textwidth}
\vspace{0pt}
\centering
\includegraphics[width=\linewidth]{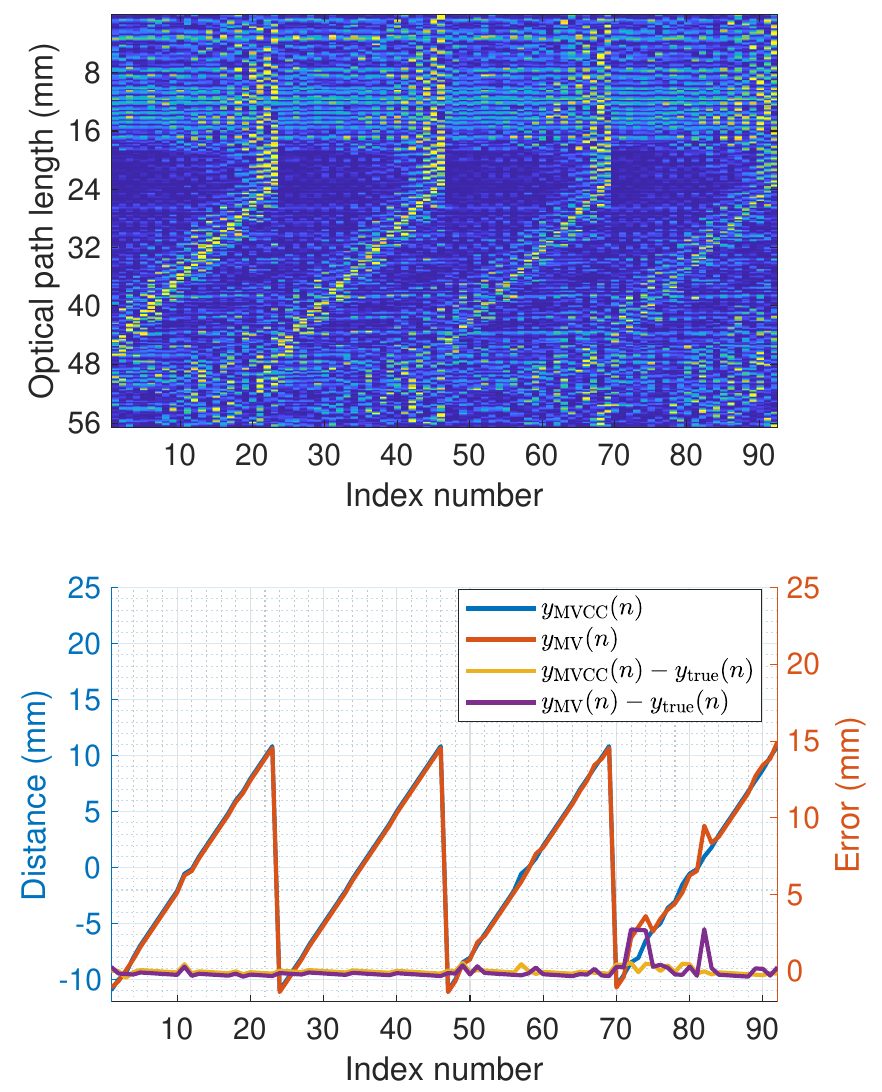}
\caption{RDM of a skin phantom. The position of the skin phantom can be visually tracked in the radargram for the first three decays of distance. During the fourth reduction in distance, the power of the tracked peak decreases noticeably due to the slight curvature of the skin phantom. The error obtained with MVCC is substantially smaller than with MV.}\label{fig:RDM_SP_c}
\end{subfigure}
\caption{The upper radargrams depict the linearly varying sample positions as continuous traces. The lower plots show the estimated relative distances, $y_{\mathrm{MVCC}}(n)$ and $y_{\mathrm{MV}}(n)$ and their errors relative to the reference trajectory $y_{\mathrm{true}}(n)$.}
\label{fig:RDM}
\end{figure*}

Relative distance measurements (RDMs) were performed using the T-Sweeper spectroscopy system~\cite{Zauber2026}. Although the instrument supports a bandwidth exceeding 1.2~THz, the effective measurement bandwidth in the reported setup was 400~GHz.
A metal plate and a skin phantom served as targets to evaluate controlled distance variations. These targets followed a sawtooth-like trajectory, characterized by a linear reduction in the distance toward the antenna, followed by a rapid return to the maximum distance. Between successive cycles, the target was laterally shifted by 1 mm perpendicular to its surface. Figure~\ref{fig:RDM_MP_a} illustrates the RDM setup, comprising the transmitter (Tx) and receiver (Rx) of the T-Sweeper, a Y-coupler (light blue) for directing the signal, and a translation stage that holds the sample and controls its position. Two algorithms were used for distance estimation. Maximum-value (MV) detection identifies the peak of the time-domain signal, while maximum-value cross-correlation (MVCC) estimates the target position by locating the maximum of the cross-correlation with a matched-filter reference. The root-mean-square error (RMSE) values in Table~\ref{tab:rmse_rdm} illustrate how characteristics of the target affect distance estimation. For the metal plate, MV and MVCC yield RMSE values of 0.0625 and 0.1060~mm, respectively. For the skin phantom, correlation-based MVCC reduces the RMSE from 0.6085 to 0.1897~mm compared with MV. This reduction of approximately 69\% illustrates the potential of matched-filter-based processing for distance estimation with tissue-representative targets. The corresponding distance measurements for the metal plate and skin phantom are presented in Fig.~\ref{fig:RDM}\subref{fig:RDM_MP_b} and Fig.~\ref{fig:RDM}\subref{fig:RDM_SP_c}, respectively. The upper plots show the radargrams, whereas the lower plots compare the distance estimates $y_{\mathrm{MV}}(n)$ and $y_{\mathrm{MVCC}}(n)$ with the reference trajectory $y_{\mathrm{true}}(n)$ and show the corresponding estimation errors.

\begin{table}[!t]
\caption{RMSE of the RDMs using MV and MVCC detection.}
\label{tab:rmse_rdm}
\centering
\scriptsize
\renewcommand{\arraystretch}{1.15}
\begin{tabular}{|l|c|c|}
\hline
\textbf{Sample} & \textbf{MV} & \textbf{MVCC} \\
\hline
Metal plate
    & $0.0625\,\mathrm{mm}$ & $0.1060\,\mathrm{mm}$ \\
Skin phantom
    & $0.6085\,\mathrm{mm}$ & $0.1897\,\mathrm{mm}$ \\
\hline
\end{tabular}
\end{table}  

The improvement achieved by correlation-based estimation for the skin phantom highlights the dependence of radar distance estimation on target displacement, reflection characteristics, and signal processing. Accounting for these target-specific properties becomes particularly important when physiological motion is accompanied by local changes in tissue geometry, as in muscle contraction.

\subsection{Wireless Muscle Sensing and Validation Systems}
\label{sec:muscle}

Beyond respiration and controlled displacement measurements, EM sensing offers the prospect of investigating localized muscle activity. Muscle contraction involves both electrical activation and mechanical deformation, raising the question of how these processes can be distinguished and related to the measured EM response. This distinction is particularly relevant to applications requiring accurate assessment of muscle activity, including rehabilitation, prosthetic control, biomedical engineering, and human-machine interaction~\cite{Benitez,Zheng,Parajuli}. Electromyography (EMG) is widely used for this purpose, but established approaches have practical and methodological limitations. Needle EMG provides spatially selective recordings but is invasive, whereas surface EMG (sEMG) is noninvasive but can be affected by crosstalk, limited sensitivity to deeper muscles, and motion artifacts \cite{Farrell,JarqueBou,Merletti,DeLuca}. Multi-channel and high-density systems may additionally require numerous electrodes, cables, and acquisition hardware, which can reduce comfort and limit usability in mobile or long-term applications \cite{Song}. These limitations motivate complementary wireless and contactless sensing approaches in the microwave, mmWave, and THz ranges. EM waves can interrogate tissue without requiring a conventional wired electrode interface, potentially reducing cabling and mechanical constraints on the user. Such approaches may be particularly interesting for rehabilitation, wearable systems, and prosthetic control, where freedom of movement and unobtrusive sensing are important. Microwave-based investigations have already demonstrated the potential of EM tissue sensing over a broad frequency range and have examined penetration, reflection, and scattering in biological tissues \cite{Prokscha2024Multifaceted}. At higher frequencies, THz technologies additionally offer possibilities for highly localized sensing and miniaturized or passive wireless readout concepts. In particular, graphene-based epidermal electronics provide a potential route toward electrically tunable THz reflection and absorption, where physiological electrical potentials may influence the state of the graphene layer and thereby modulate the remotely measured THz response \cite{Dash,Schaberg2025Graphene}. Despite this flexibility, interpreting wireless EM measurements requires distinguishing physiological changes in the tissue from changes in the measurement geometry. Muscle contraction changes muscle shape and produces deformation of the overlying skin \cite{Maiti}. These deformations can alter the sensor-to-skin distance, surface curvature, local orientation, and tissue geometry, all of which may affect EM reflection and scattering. Reliably distinguishing these contributions in contactless EM measurements of localized muscle activity remains an open research challenge. High-density surface electromyography (HD-EMG) and multi-view three-dimensional digital image correlation (3D-DIC) provide complementary electrophysiological and mechanical references for future experimental validation of wireless muscle sensing.

\begin{figure*}[!htb]
	\centering
	\begin{subfigure}[t]{0.3\textwidth}
		\vspace{0pt}
		\centering
		\includegraphics[width=\linewidth,height=4.5cm,keepaspectratio]{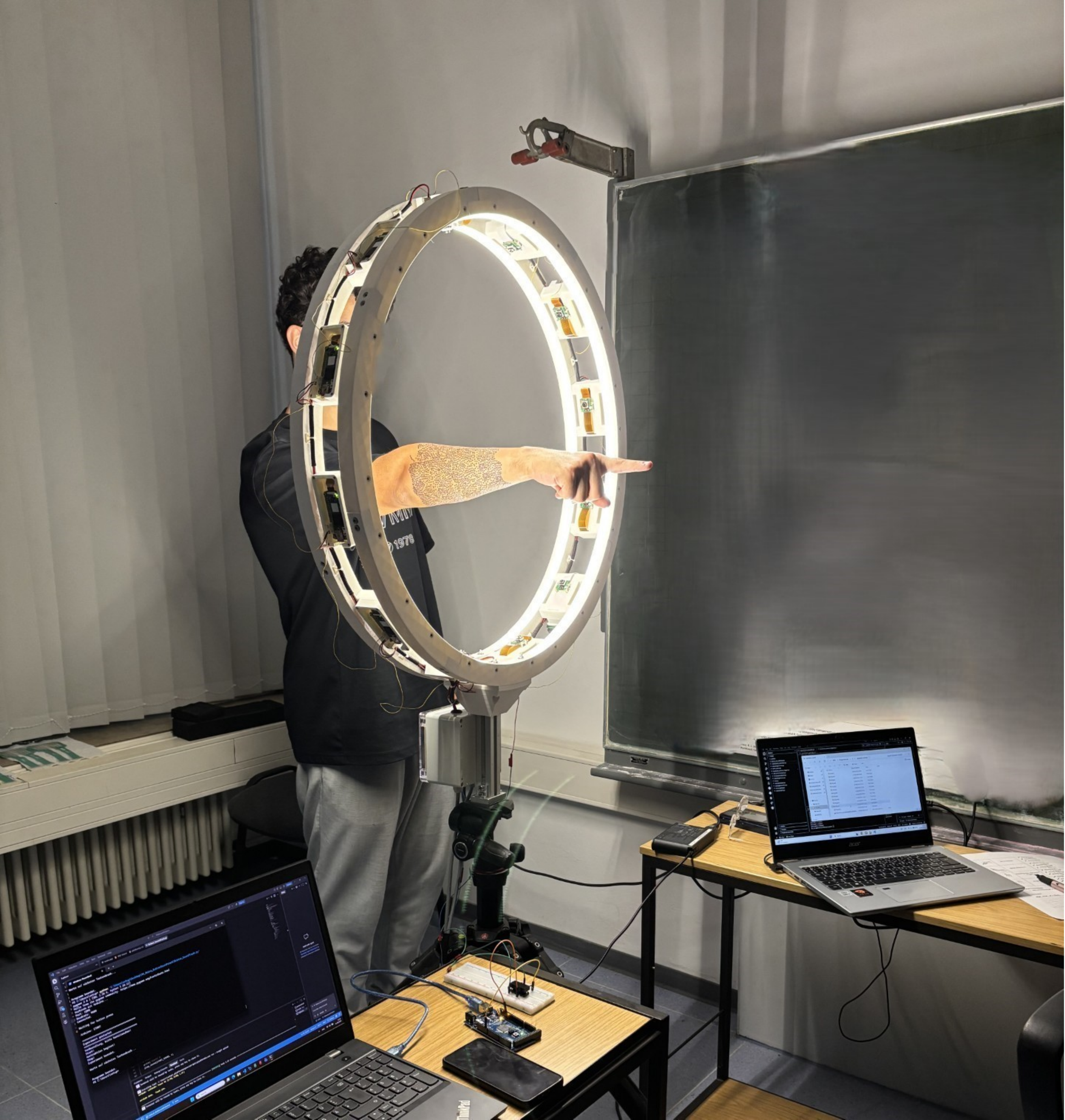}
		\caption{Multi-View 3D-DIC setup}
        \label{fig:mutltidic_setup}
	\end{subfigure}
	\hfill
	\begin{subfigure}[t]{0.3\textwidth}
		\vspace{0pt}
		\centering
		\includegraphics[width=\linewidth,height=4.5cm,keepaspectratio]{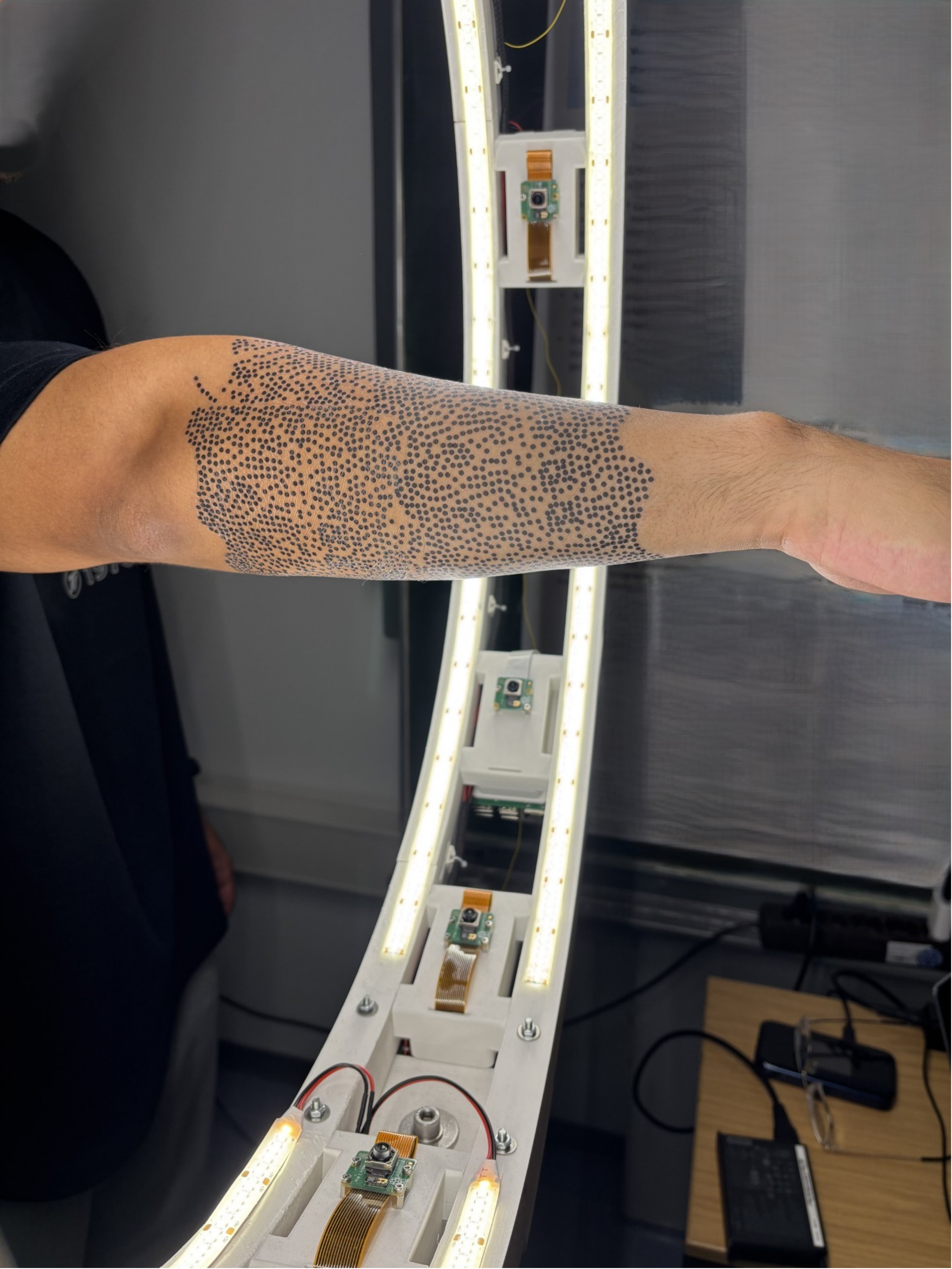}
		\caption{Forearm with applied speckle pattern}
        \label{fig:mutltidic_setup_forearm}
	\end{subfigure}\hfill
	\begin{subfigure}[t]{0.3\textwidth}
		\vspace{0pt}
		\centering
		\includegraphics[width=\linewidth,height=4.5cm,keepaspectratio]{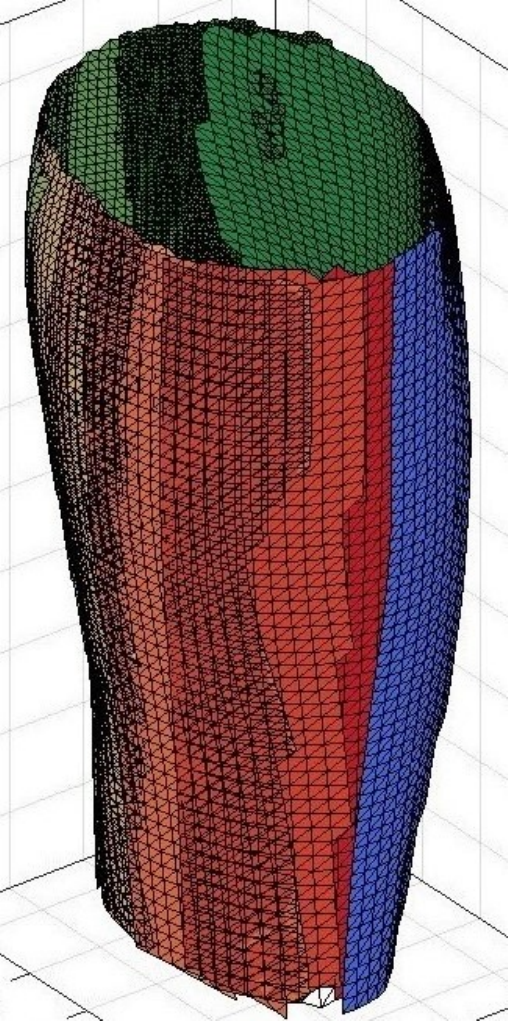}
		\caption{Reconstructed 3D forearm}
        \label{fig:multidic_result_forearm_rest}
	\end{subfigure}
	\caption{Multi-view 3D-DIC measurement and reconstruction of the human forearm at rest: (a) experimental setup with the camera ring, (b) forearm positioned within the camera ring with an applied speckle pattern, and (c) reconstructed 3D forearm using the MultiDIC framework.}
	\label{fig:multidic}
\end{figure*}

\subsubsection{HD-EMG as an Electrophysiological Reference}
HD-EMG provides a noninvasive method for spatially resolving electrical muscle activity. In contrast to conventional bipolar sEMG, closely spaced electrode grids enable the analysis of electrophysiological features such as motor-unit action potentials and muscle innervation zones \cite{Barbero,Campanini,Hug,Avrillon}. HD-EMG was investigated as a reference for future THz-based epidermal electronics \cite{Santhakumaran2025EMG}. Using an 8×8 electrode grid on the Musculus flexor carpi radialis, characteristic 180° phase reversals associated with the innervation-zone region were reproducibly observed during isometric contractions at 30\% and 60\% maximum voluntary contraction. These results demonstrated the suitability of HD-EMG as a spatially resolved electrophysiological reference for evaluating novel EM muscle-sensing concepts. HD-EMG, however, does not directly quantify the mechanical deformation of the skin surface. A complementary reference is therefore required to characterize geometric changes that may influence contactless microwave or THz measurements.

\subsubsection{Multi-View 3D-DIC as a Mechanical Reference}
Multi-view 3D-DIC provides a contactless optical method for measuring full-field surface deformation. The MultiDIC framework developed by Solav et al. combines camera calibration, two-dimensional image correlation, stereo reconstruction, and merging of multiple surface views to determine three-dimensional shape, displacement, and deformation \cite{Solav1,Solav2}. Within terahertz.NRW, a custom twelve-camera system based on this approach was developed in cooperation with the Robotics Innovation Center of the German Research Center for Artificial Intelligence in Bremen \cite{Santhakumaran2026Camera}. The cameras are arranged around the forearm in a 3D-printed ring, allowing the curved skin surface to be observed from multiple perspectives (Fig.~\ref{fig:multidic}\subref{fig:mutltidic_setup}). Planar and cylindrical calibration objects are used to determine the camera parameters required for subsequent 3D reconstruction.

Initial proof-of-concept measurements showed gesture-dependent forearm deformation during fist clenching and wrist flexion and extension. The first principal stretch ($\lambda_1$) revealed different deformation patterns between resting and active conditions and between the flexor and extensor surfaces. These results demonstrate that surface geometry changes measurably during muscle activation and therefore represents an important factor when interpreting EM reflection and scattering. Further validation of the camera system is ongoing, with particular emphasis on calibration accuracy, three-dimensional reconstruction, and surface coverage. Compared with the initial proof-of-concept study \cite{Santhakumaran2026Camera}, improvements to the calibration object and the application of the speckle pattern using tattoo transfer paper (Fig.~\ref{fig:multidic}\subref{fig:mutltidic_setup_forearm}) have resulted in visibly improved 3D reconstructions. For one subject, the initial result in Fig.~\ref{fig:multidic}\subref{fig:multidic_result_forearm_rest} illustrates a more complete and consistent reconstruction of the forearm surface at rest. The deformation analysis and quantitative validation of the system remain incomplete. Future investigations will focus on reconstruction accuracy, reproducibility, and the reliable quantification of muscle-induced surface deformation to establish the system as a mechanical reference for future microwave and THz sensing applications. By combining the complementary electrophysiological and mechanical information from HD-EMG and multi-view 3D-DIC, these reference systems offer a basis for validating wireless microwave- and THz-based muscle sensing and for assessing whether future contactless or remotely read systems can provide reliable information on muscle activity while reducing the cabling and physical constraints associated with conventional measurement technologies.

\section{Tissue Electromagnetics for Biomedical Systems}
\label{sec:local}

While radar measurements provide information about physiological motion, the amplitude and phase of the returned signal also depend on the dielectric properties and geometry of the interrogated tissue. Understanding these contributions requires a closer examination of EM interactions with biological tissue across different spatial scales. Across microwave, mmWave, and THz frequencies, reflection, transmission, absorption, and scattering shape the response according to tissue properties, anatomical geometry, and measurement configuration. These interactions can be characterized in terms of reflected signals, local power deposition, and attenuation along tissue propagation paths. Their interpretation requires an understanding of the dielectric properties of tissue and the spatial scales at which tissue heterogeneity influences EM field distributions. Representative dielectric models and anatomical characteristics provide a basis for discussing the applicability of homogenization and the spatial distribution of the absorbed power. The discussion then extends to macroscopic propagation, examining interfacial reflection, absorption within tissue, and attenuation of signals traveling toward and returning from a reflecting target. Within this framework, localized THz near-field sensing illustrates how dielectric contrast, field confinement, and sensor--sample interactions govern the measurement response. These considerations also provide the physical basis for the subsequent discussion of in-body biosensing and wireless communication.

\subsection{Dielectric Characterization and Tissue Models}

The material basis of these interactions is described by the complex relative permittivity, $\varepsilon_r^*(f)=\varepsilon_r'(f)-j\varepsilon_r''(f)$, also termed the dielectric function, where $f$ is frequency and $j^2=-1$. With the $e^{j\omega t}$ time convention and $\omega=2\pi f$, the real component $\varepsilon_r'$ describes dielectric polarization, while $\varepsilon_r''$ accounts for losses arising from processes such as dipolar relaxation and ionic conduction when included in the effective permittivity. For the lossy dielectric materials considered here, the loss component satisfies $\varepsilon_r''>0$. Both permittivity components determine the complex refractive index and wave impedance, thereby influencing reflection at tissue interfaces, phase accumulation, and attenuation during propagation. Broadband dielectric characterization established the basis for parametric tissue models spanning frequencies from 10~Hz to 100~GHz~\cite{Gabriel1996}, followed by mmWave measurements and THz spectroscopy that extended dielectric investigations toward higher frequencies~\cite{Chahat2011Skin,Alekseev2007Skin,Pickwell2004APL}. At frequencies where tissue attenuation is high, the EM response becomes increasingly sensitive to the properties of superficial tissue layers. Consequently, both the dielectric properties and thicknesses of these layers become important for interpreting skin measurements. Layered descriptions therefore incorporate the stratum corneum (SC), deeper skin regions, and their interfaces~\cite{Wang2021Skin,Christ2025Skin}. The relevance of these properties to biomedical sensing is illustrated by THz investigations of skin hydration profiles~\cite{Ding2024Hydration} and studies of dielectric contrast between healthy skin and basal cell carcinoma~\cite{Mattana2024Cole}.

In addition to its dielectric properties, the anatomical structure of the tissue influences the interaction with EM waves. High-frequency ultrasound measurements, for example, reported mean skin thicknesses of 1.19 and 1.44~mm at proximal ventral and dorsal forearm locations, respectively~\cite{VanMulder2017}. The design of tissue experiments also depends on the availability of suitable human samples, ethical and consent requirements, and the condition of the collected tissue. Porcine skin specimens are particularly useful for ex vivo investigations because of their structural similarities to human skin, allowing naturally layered tissue to be studied under controlled laboratory conditions~\cite{KhiaoIn2019}. Previous free-space measurements from 6 to 100~GHz examined porcine samples of approximately 3~mm containing epidermal and dermal tissue, together with samples of approximately 5~mm that also included subcutaneous adipose tissue~\cite{Prokscha2024Multifaceted}. Artificial tissue phantoms provide greater control over material composition and sample geometry, facilitating repeated measurements, systematic parameter studies, and comparisons between EM measurement systems~\cite{Prokscha2023Artificial}. Recent work on robust inverse dielectric design has extended this approach by evaluating homogeneous skin-phantom permittivities against prescribed channel-loss tolerances across published skin reference models, incidence angles, and polarizations~\cite{Prokscha2026InversePhantom}. These experimental and modeling approaches differ in their degree of anatomical realism and the extent to which individual parameters can be controlled. When interpreting EM measurements, it is therefore important to distinguish between the thickness of individual anatomical layers, the total specimen thickness, and the depth at which EM power is evaluated. As an example of a homogeneous skin description, the Chahat wrist/forearm model is evaluated over 10--60~GHz~\cite{Chahat2011Skin}. To additionally account for anatomical layering, the Christ model incorporates a 20~$\mu$m SC and an underlying dispersive skin layer, with the thin-SC mean description evaluated over 15--110~GHz~\cite{Christ2025Skin}. The investigation is then extended toward THz frequencies using the double-Debye model of Pickwell over 100--500~GHz~\cite{Pickwell2004APL}. Within these numerical evaluation intervals, each model retains its original dielectric parameters and anatomical assumptions. This allows the resulting differences in reflection, absorption, and depth-dependent power transport to be examined in relation to the respective tissue descriptions. However, the applicability of such macroscopic descriptions depends on how the underlying tissue microstructure influences the EM quantity under investigation.

\subsection{At what frequency does the EM wave begin to 'sense' the cellular microstructure of the tissue?}

\begin{figure*}[!tb]
\centering
\includegraphics[width=0.98\textwidth]{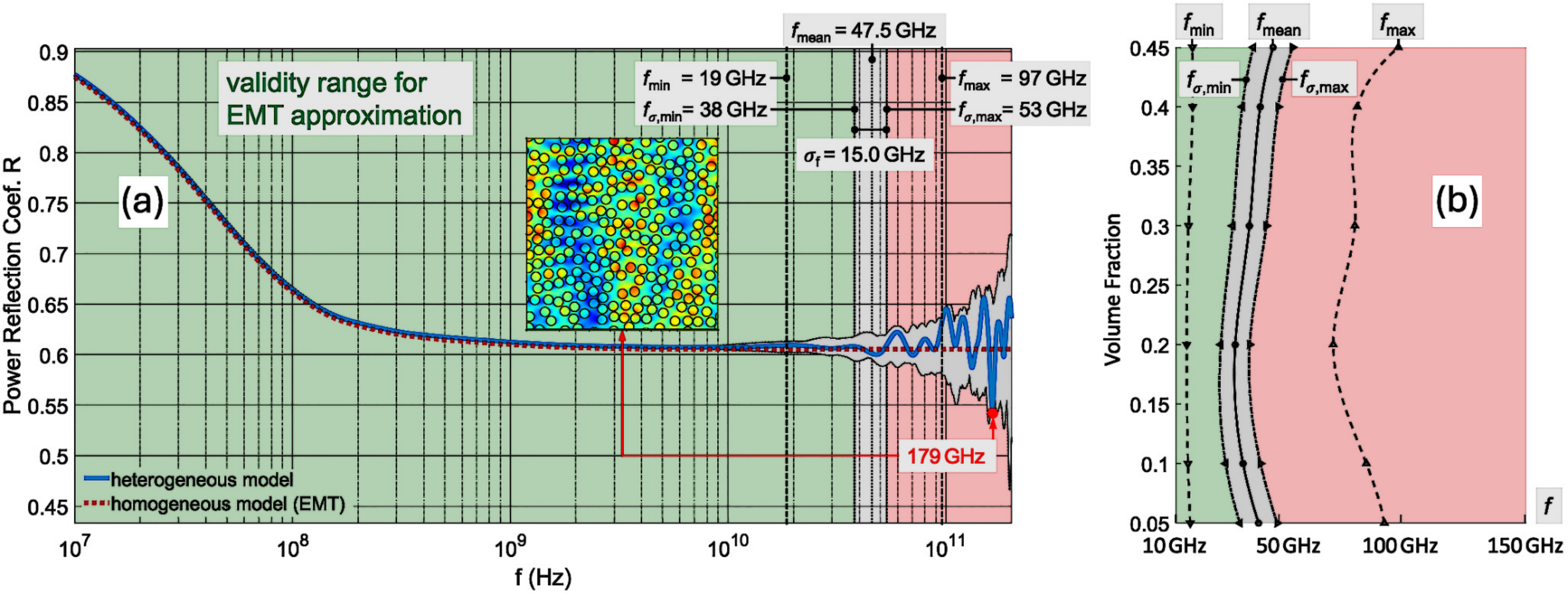}
\caption{Simulated power reflectance $R$ of stochastically modeled subcutaneous fat layers (hypodermis), from a Monte Carlo analysis of 220 tissue realizations with spherical fat cells (adipocytes, 50~$\mu$m in diameter) at a volume fraction of 45\%. (a) Power reflectance $R$ versus frequency for the homogenized model based on EMT (red dashed curve) and the heterogeneous microstructure model (blue solid curve). The inset shows one stochastic arrangement of the fat cells and the corresponding distribution of the time-averaged electric field magnitude at 179~GHz. The expected value of the cutoff frequency $f_{\mathrm{mean}}$, at which the heterogeneous model deviates from the homogeneous one by 2\%, is 47.5~GHz. Below this frequency (green shaded area) the homogeneous EMT model is valid. Above it (red shaded area), the reflectance of the heterogeneous model varies strongly, and these variations can be exploited, for example, for tissue sensing. (b) Expected value and standard deviation of the cutoff frequency as a function of the adipocytes' volume fraction.}
\label{fig:erni_emt_limit}
\end{figure*}

\begin{figure*}[!tb]
\centering
\includegraphics[width=0.92\textwidth]{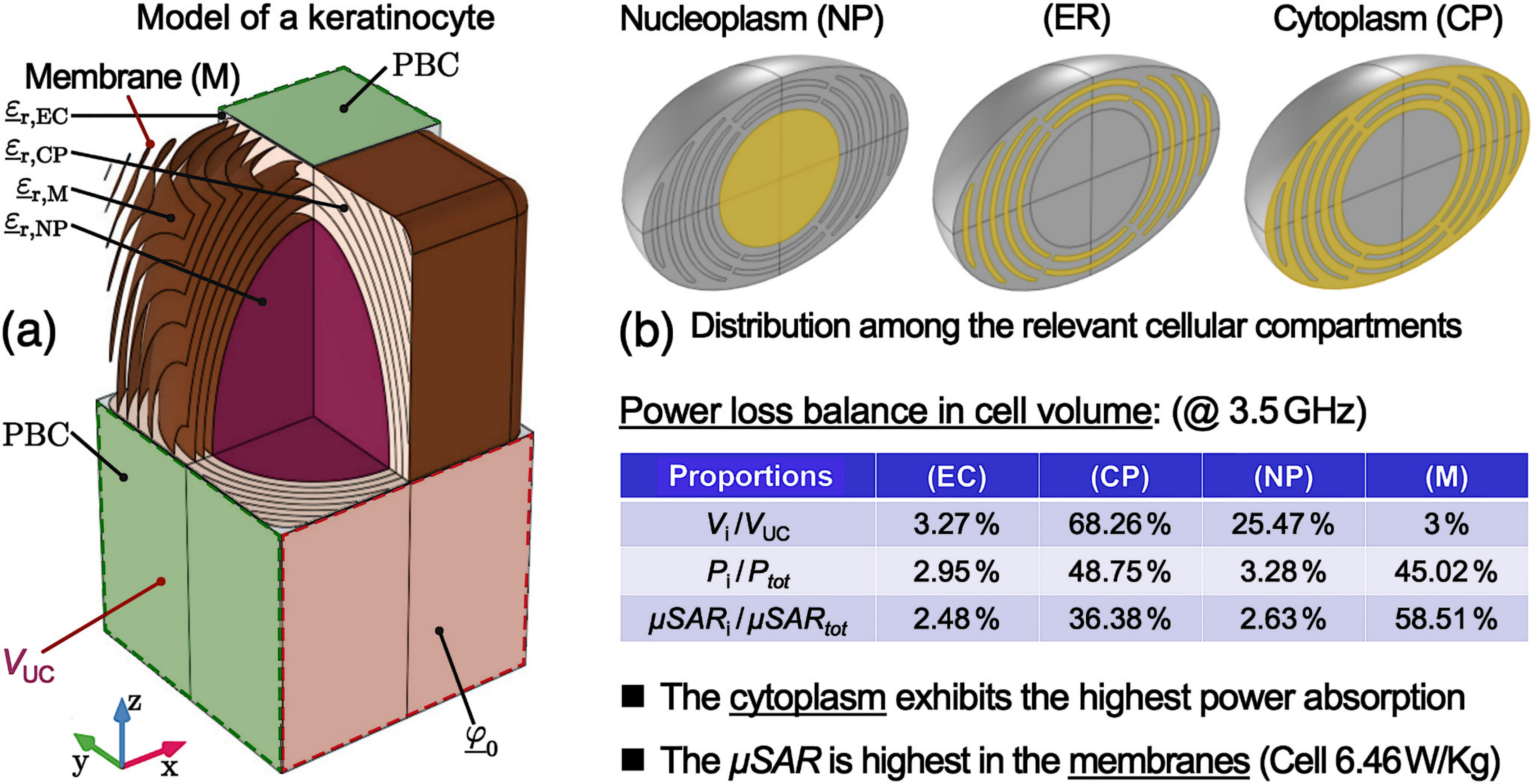}
\caption{Simulated electromagnetic energy deposition in the epidermis. (a) Digital twin of a keratinocyte with highly simplified organelles and their membranes, embedded in a cuboid unit cell (UC). The unit cell can be repeated periodically in all directions to represent the complete epidermal microstructure. (b) The different cell compartments considered in the model (highlighted in yellow) and their share of the dissipated power at 3.5~GHz. The compartments are the nucleus (nucleoplasm), the endoplasmic reticulum (ER), the cytoplasm (CP), and the extracellular medium (EC), which fills the interstitial space between the cells. $V_i/V_{\mathrm{uc}}$ is the volume fraction, $P_i/P_{\mathrm{tot}}$ the fraction of dissipated power, and $\mu\mathrm{SAR}_i/\mu\mathrm{SAR}_{\mathrm{tot}}$ the ratio of the microscopic specific absorption rate (SAR) in compartment $i$ to the total.}
\label{fig:erni_cell_power}
\end{figure*}

Before turning to reliable macroscopic multilayer tissue models for in-body communications, we briefly discuss EM interactions with the skin's cellular microstructure through two illustrative (numerical) examples (Figs.~\ref{fig:erni_emt_limit} and~\ref{fig:erni_cell_power}): (i) multiscale EM digital twins~\cite{Froehlich2014Multiscale} that explicitly resolve this microstructure are compared with a conventional tissue model~\cite{Alekseev2007Skin,Ziskin2018TissueModels}, which homogenizes the microstructure using effective medium theory (EMT); and (ii) refined digital twins are used to reveal where EM energy is absorbed at the cellular and subcellular levels.

As a first example, we modeled the hypodermis as randomly packed spherical adipocytes (50~$\mu$m in diameter) in a homogeneous background. Using full-wave finite-element method (FEM) simulations in COMSOL Multiphysics, we calculated its normal-incidence reflection response from 10~MHz to 200~GHz for cell volume fractions of 5--45\%. For comparison, we obtained effective material parameters consistent with EMT from a quasi-static EM analysis by placing the microstructure between parallel capacitor plates and extracting its effective dielectric function and conductivity from the simulated admittance. Figure~\ref{fig:erni_emt_limit}(a) compares the reflection responses of two fat-layer digital twins at a 45\% cell volume fraction: an explicit adipocyte microstructure (blue solid curve), evaluated over 220 random arrangements by Monte Carlo analysis, and a single frequency-dependent effective medium representing all arrangements (red dashed curve). The responses diverge at several tens of gigahertz. A 2\% deviation threshold yields a mean cutoff frequency $f_{\mathrm{mean}}$ of 47.5~GHz, with the corresponding standard deviation. Below this cutoff, homogenization satisfies the adopted criterion for this reflection observable. Above it, the oscillatory deviations indicate the need to account for the explicit microstructure in the modeled configuration. Figuratively, the wave may begin to ``sense'' the cellular structure as its half-wavelength approaches characteristic lengths -- the microstructure correlation length, mean intercellular spacing, or cell size -- allowing resonant interference. Based on 2780 arrangements, Fig.~\ref{fig:erni_emt_limit}(b) shows only a weak dependence of the cutoff on cell volume fraction. The pronounced spectral oscillations reflect enhanced resonant interactions, suggesting opportunities for tissue sensing. These results reveal a surprisingly low upper frequency limit for EMT-based models~\cite{Jerbic2020Limits}.

\subsection{Where exactly is the EM power absorbed within the tissue?}

Turning from reflection to local energy absorption, the second example uses a realistic digital twin of cells~\cite{Jerbic2024Dissertation} in the viable epidermis~\cite{Jerbic2023Subcellular}, which extends up to 250~$\mu$m in thickness. Figure~\ref{fig:erni_cell_power}(a) shows a simplified, box-shaped keratinocyte comprising the nucleus, endoplasmic reticulum, cytoplasm, and internal membranes. Over roughly 30 days, the keratinocyte migrates from its origin in the basal layer toward the skin surface, changing shape before being shed as a dead, cornified cell (corneocyte). Repeating this cell model in three dimensions using periodic boundary conditions (PBCs) approximates the entire epidermis. This hierarchical, multiscale EM digital twin allowed us, for the first time, to resolve where incident radio-wave power is absorbed within its microstructure. For example, at 3.5 GHz in the 5G mid-band, the cytoplasm absorbs approximately 49\% of the power while occupying 68\% of the cell volume [Fig.~\ref{fig:erni_cell_power}(b)]. Cellular EM exposure is quantified by $\mu$SAR, the local counterpart of the specific absorption rate (SAR), which underlies the relevant International Commission on Non-Ionizing Radiation Protection (ICNIRP) exposure restrictions~\cite{ICNIRP2020} and relates to tissue heating. The highest $\mu$SAR, with a share of almost 59\%, occurs at internal membranes, despite their occupying only 3\% of the cell volume. Its local peak is 6.46~W/kg, whereas the general-public restriction of 2~W/kg refers to SAR averaged over 10 g of tissue. The quantities therefore represent different spatial averaging scales. The resulting 58\% variability in epidermal $\mu$SAR due to cellular heterogeneity motivates EM microdosimetry. Although the reported mean $\mu$SAR values are below the numerical reference of 2~W/kg, assessment against the cited restriction requires the prescribed mass averaging. Together, these examples illustrate how the microstructure of skin may contribute to dispersion and absorption in body-related communication channels and biomedical sensing.

\subsection{Where does the EM energy go?}

While cellular models provide insight into the spatial distribution of absorbed energy, macroscopic dielectric descriptions allow EM power transport through tissue to be quantified over larger distances. Their applicability depends on the tissue structure, operating frequency, and EM observable of interest. Within these model assumptions, the following analysis distinguishes the power reaching a given observation depth from the echo returning from a reflecting target.

\begin{figure*}[!tb]
    \centering
    \begin{subfigure}[t]{0.48\textwidth}
        \centering
        \includegraphics[width=\linewidth]{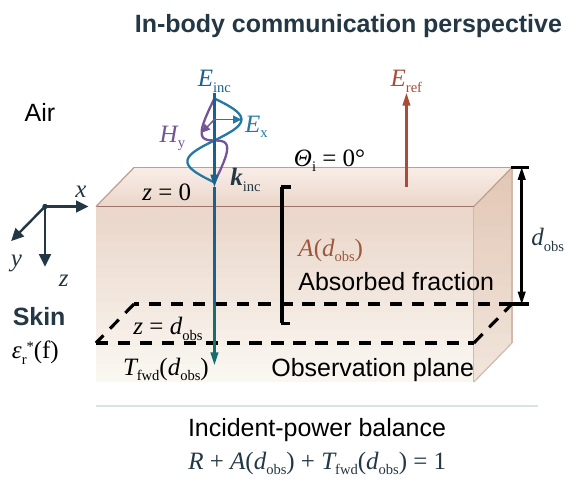}
        \caption{}
        \label{fig:dsv_forward}
    \end{subfigure}\hfill
    \begin{subfigure}[t]{0.48\textwidth}
        \centering
        \includegraphics[width=\linewidth]{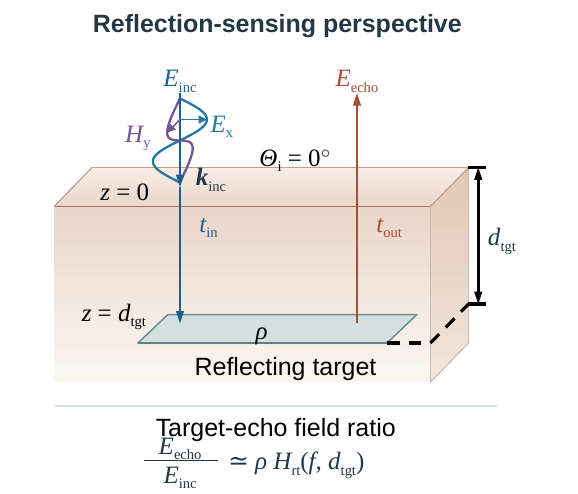}
        \caption{}
        \label{fig:dsv_echo}
    \end{subfigure}
    \caption{Two independent configurations for a plane wave normally incident on homogeneous skin. (a) The incident power is partitioned into the fraction $R$ reflected at the surface, the fraction $A$ absorbed above the observation plane, and the fraction $T_{\mathrm{fwd}}$ crossing that plane at depth $d_{\mathrm{obs}}$. (b) A target at depth $d_{\mathrm{tgt}}$ produces an echo. The first return depends on the local field reflection coefficient $\rho$, transmission across the air--skin interface in both directions, and propagation through the skin over a distance $2d_{\mathrm{tgt}}$.}
    \label{fig:dsv_scenario}
\end{figure*}

Figure~\ref{fig:dsv_scenario} illustrates the two configurations considered in the following analysis. In the forward-power configuration (Fig.~\ref{fig:dsv_scenario}\subref{fig:dsv_forward}), the observation depth $d_{\mathrm{obs}}$ defines the plane across which the power flux is evaluated. This plane serves as a reference for the energy balance within the tissue. By contrast, in Fig.~\ref{fig:dsv_scenario}\subref{fig:dsv_echo}, the target depth $d_{\mathrm{tgt}}$ specifies the position of a reflecting interface, with a round-trip propagation distance of $2d_{\mathrm{tgt}}$. The practical consequence of dielectric dispersion becomes clear when the incident EM power is followed from the tissue surface to a selected observation depth. Consider a normally incident plane wave at a planar air--skin interface, with skin modeled initially as a homogeneous, isotropic, nonmagnetic, semi-infinite medium. Its complex refractive index is $n^*(f)=n'(f)-jn''(f)=\sqrt{\varepsilon_r^*(f)}$, with the square-root branch chosen such that $n'>0$ and $n''\geq0$. Here, $n'$ governs phase propagation and $n''$ governs electric-field attenuation. The free-space wavenumber $k_0=2\pi f/c_0$ contains the speed of light in vacuum, $c_0$. At normal incidence, the Fresnel relation gives the air-side reflected power fraction $R(f)=\left|(1-n^*)/(1+n^*)\right|^2$, so the fraction $1-R$ enters the homogeneous tissue. Within the tissue, the electric-field amplitude at depth $d$ is attenuated by $\exp(-\alpha d)$, where $\alpha(f)=k_0n''(f)$ is the field-amplitude attenuation coefficient. Consequently, the power decays with $\exp(-\mu_{\mathrm a}d)$, where $\mu_{\mathrm a}(f)=2\alpha(f)$ is the power absorption coefficient in the homogeneous, nonscattering medium. With $P_{\mathrm{inc}}$ denoting the incident normal power flux and $P(d)$ the net power flux at the observation plane, the normalized forward power is

\begin{equation}
T_{\mathrm{fwd}}(f,d)=\frac{P(d)}{P_{\mathrm{inc}}}=(1-R)\exp[-\mu_{\mathrm a}(f)d].
\label{eq:jmw_v4_forward}
\end{equation}

Equation~(\ref{eq:jmw_v4_forward}) combines reflection at the entry interface with absorption along the propagation path. The power fraction deposited between the surface and the observation plane follows as $A(f,d)=1-R-T_{\mathrm{fwd}}(f,d)$, yielding the energy balance $R+A+T_{\mathrm{fwd}}=1$. Accordingly, $T_{\mathrm{fwd}}$ quantifies the fraction of incident power crossing a specified tissue plane and provides a direct measure of depth-dependent forward transport. Absorption along a homogeneous propagation path introduces a loss of $L_{\mathrm{abs}}=-10\log_{10}[\exp(-\mu_{\mathrm a}d)]\approx4.343\mu_{\mathrm a}d$ in decibels. Equivalently, the field-amplitude attenuation coefficient $\alpha=\mu_{\mathrm a}/2$ yields $L_{\mathrm{abs}}\approx8.686\alpha d$, where the numerical factors follow from the logarithmic definitions of power and amplitude attenuation. For waves entering tissue from air, reflection at the tissue surface further influences the power available at depth $d$. The resulting forward attenuation, $L_{\mathrm{fwd}}=-10\log_{10}T_{\mathrm{fwd}}$, therefore captures the combined effects of interface reflection and propagation through the absorbing medium. For anatomically layered skin, the energy balance must additionally account for partial reflections at internal tissue interfaces. In the stratified model considered here, reflections occur at the air--SC boundary and at the interface between the SC and deeper skin, giving rise to forward- and backward-propagating fields. The resulting interference influences both the reflected power at the tissue surface and the net power transported into deeper tissue. A layer-resolved solution accounts for these interactions while preserving the energy balance $R+A+T_{\mathrm{fwd}}=1$, provided that $T_{\mathrm{fwd}}$ is evaluated from the net power flux across the observation plane and normalized to the incident power. The same energy balance can thus be applied to both homogeneous and layered tissue descriptions.

\begin{figure*}[!tb]
    \centering
    \includegraphics[width=0.81\textwidth]{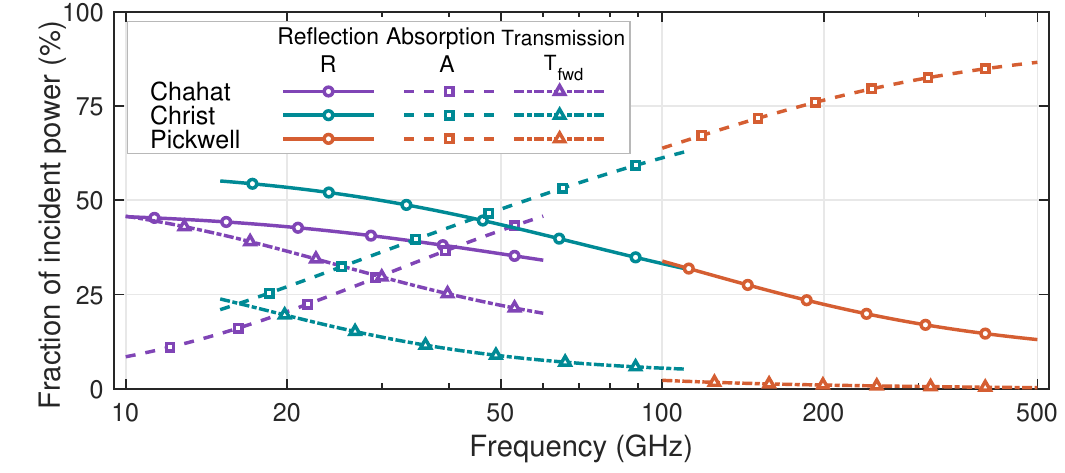}
    \caption{Normalized partition of incident EM power for normally incident
    plane waves at an observation depth of $d=0.50$~mm.
    Solid, dashed, and dash-dotted lines represent the power fraction $R$
    reflected into air, the power fraction $A$ absorbed between the tissue
    surface and the observation plane, and the net forward power fraction
    $T_{\mathrm{fwd}}$ crossing that plane, respectively.
    Colors distinguish the dielectric skin descriptions of Chahat
    (10--60~GHz), Christ (15--110~GHz), and Pickwell
    (100--500~GHz)~\cite{Chahat2011Skin,Pickwell2004APL,Christ2025Skin}.
    All quantities are normalized to the incident power and satisfy
    $R+A+T_{\mathrm{fwd}}=1$ at each evaluated frequency.}
    \label{fig:jmw_v4_energy}
\end{figure*}

Applying this balance to the three dielectric skin models reveals how the incident power is distributed among surface reflection, absorption within the tissue, and net forward transport across the observation plane at $d_{\mathrm{obs}}=0.50$~mm, as illustrated in Fig.~\ref{fig:jmw_v4_energy}. At 60~GHz, the Chahat model predicts 34.1\% reflection and 45.8\% absorption, leaving 20.1\% of the incident power to cross the observation plane. For the same frequency, the layered Christ model yields higher reflected and absorbed power fractions of 40.9\% and 51.5\%, respectively. Consequently, the remaining forward power decreases to 7.6\%. These differences arise from the combined influence of the dielectric parameters and anatomical representations adopted by the two models. At THz frequencies, the Pickwell model illustrates a different aspect of EM power transport. Near 300~GHz, the reflected power fraction is approximately 17.3\%, indicating that a substantial portion of the incident power enters the tissue. However, 82.0\% of the incident power is absorbed within the first 0.50~mm, leaving only about 0.7\% to cross the observation plane. Low surface reflection can therefore coexist with strong attenuation within a shallow tissue region. Together, the three examples illustrate how dielectric dispersion and anatomical modeling influence the distribution of EM power between reflection, absorption, and forward transport. This power balance quantifies energy delivery within tissue and prepares the analysis of reflected signals, which travel through the same material on their return to the receiver.

\subsection{Biomedical Observables and Applications}

Whereas forward transport describes energy reaching the observation plane, the complementary echo configuration in Fig.~\ref{fig:dsv_scenario}\subref{fig:dsv_echo} addresses how tissue interfaces and propagation paths shape the returned field. A target-associated return introduces a second traversal of the tissue. Consider a planar reflecting interface at depth $d$ in homogeneous skin, characterized locally by the complex electric-field reflection coefficient $\rho$, the ratio of reflected to incident field amplitudes at that interface. For two homogeneous, nonmagnetic media with complex refractive indices $n_1^*$ and $n_2^*$, the normal-incidence coefficient is $\rho=(n_1^*-n_2^*)/(n_1^*+n_2^*)$. Its value therefore reflects the dielectric contrast between the surrounding tissue and the embedded target. The incident wave enters the skin, propagates to the interface, undergoes local reflection, and returns through the same medium before emerging into air. The electric-field ratio for its first target-associated return is approximated by

\begin{equation}
\frac{E_{\mathrm{echo}}}{E_{\mathrm{inc}}}\simeq \rho\,t_{\mathrm{in}}t_{\mathrm{out}}\exp(-2jk_0n^*d),
\label{eq:jmw_v4_return}
\end{equation}

Here, $E_{\mathrm{inc}}$ and $E_{\mathrm{echo}}$ denote the incident and returning electric-field amplitudes in air, while $t_{\mathrm{in}}=2/(1+n^*)$ and $t_{\mathrm{out}}=2n^*/(1+n^*)$ are the field-transmission coefficients at the air--skin interface for the inward and outward paths. Propagation over the combined distance $2d$ contributes phase accumulation and field attenuation through the exponential term. Equation~(\ref{eq:jmw_v4_return}) thus identifies the first target-associated contribution to the reflected field. Higher-order interface interactions can be evaluated separately when required by the measurement geometry. This expression separates target reflection from tissue transport through the definition of $H_{\mathrm{rt}}(f,d)=t_{\mathrm{in}}t_{\mathrm{out}}\exp(-2jk_0n^*d)$, so that $E_{\mathrm{echo}}/E_{\mathrm{inc}}\simeq\rho H_{\mathrm{rt}}$. The corresponding target-normalized power-transfer factor $K(f,d)=|H_{\mathrm{rt}}(f,d)|^2$ gives the echo-transfer attenuation $L_{\mathrm{echo}}=-10\log_{10}K$. This quantity characterizes the tissue-dependent return transfer for any separately specified local reflection coefficient. Its absorption-related contribution is twice the one-way absorption loss, while the entrance and exit transmission factors also contribute to the echo. Consequently, $L_{\mathrm{echo}}$ generally differs from $2L_{\mathrm{fwd}}$, where $L_{\mathrm{fwd}}=-10\log_{10}T_{\mathrm{fwd}}$. Layer-resolved transfer factors extend the same interpretation to the stratified skin model.

\begin{figure*}[!tb]
\centering
\begin{subfigure}[t]{0.47\textwidth}
\vspace{0pt}
\centering
\includegraphics[width=\linewidth]{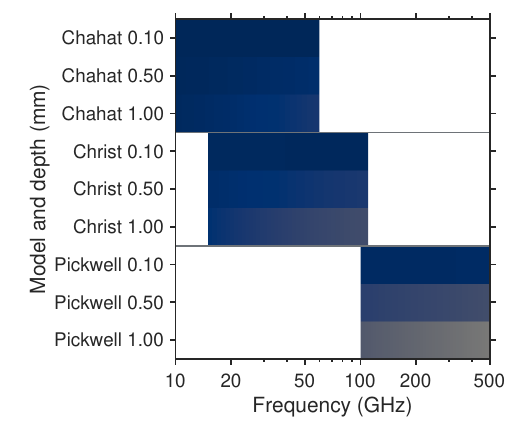}
\caption{Forward-power attenuation.}
\label{fig:jmw_v4_depth_a}
\end{subfigure}\hfill
\begin{subfigure}[t]{0.47\textwidth}
\vspace{0pt}
\centering
\includegraphics[width=\linewidth]{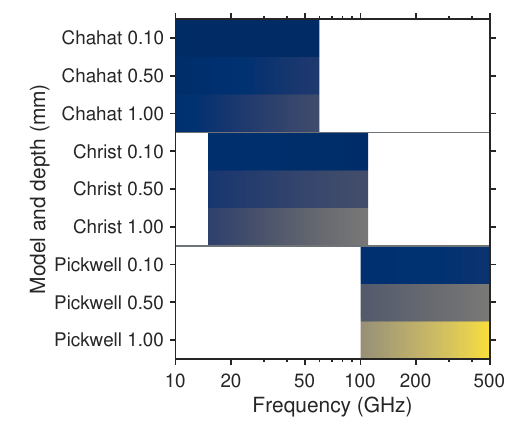}
\caption{Target-normalized echo attenuation.}
\label{fig:jmw_v4_depth_b}
\end{subfigure}

\par\vspace{0.25em}
\includegraphics[width=0.70\textwidth]{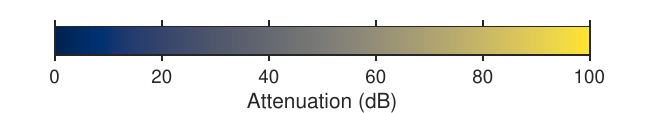}

\caption{Frequency- and depth-dependent attenuation for three independently evaluated skin descriptions at normal incidence. Each three-row model group (Chahat, Christ, and Pickwell) shows depths of $d=0.10$, $0.50$, and $1.00$~mm, corresponding to $d_{\mathrm{obs}}$ in (a) and $d_{\mathrm{tgt}}$ in (b). (a) One-way forward-power attenuation $L_{\mathrm{fwd}}=-10\log_{10}T_{\mathrm{fwd}}$, including entry-interface reflection. (b) Target-normalized first-return attenuation $L_{\mathrm{echo}}=-10\log_{10}K$, where $K=|H_{\mathrm{rt}}|^2$ quantifies tissue transport before inclusion of the local target-reflection coefficient $\rho$. Both panels have logarithmic frequency axes and share a common color scale ranging from 0 to 100~dB, enabling direct comparison of the two propagation losses. White areas indicate frequencies outside the respective model evaluation intervals.}
\label{fig:jmw_v4_depth}
\end{figure*}

Figure~\ref{fig:jmw_v4_depth} reveals how frequency and depth shape the two propagation measures. Forward attenuation in Fig.~\ref{fig:jmw_v4_depth}\subref{fig:jmw_v4_depth_a} includes power entry into tissue and propagation to each observation plane. By comparison, the echo attenuation in Fig.~\ref{fig:jmw_v4_depth}\subref{fig:jmw_v4_depth_b} includes the return traversal and is normalized to the local target reflection. The model groups and their three depths allow these paths to be compared across the respective evaluation intervals, with a common color scale permitting direct comparison of attenuation values. The impact of the additional path is especially clear in the Pickwell model near 300~GHz. At 300~GHz, the forward attenuation obtained with the Pickwell model amounts to approximately 21.8 and 42.8~dB at depths of 0.50 and 1.00~mm, respectively. Due to the additional return path, the corresponding target-normalized echo attenuation increases to 43.1 and 85.1~dB. The strength of the returned signal further depends on the local reflection coefficient of the target. For example, a local field-reflection magnitude of $|\rho|=0.1$, corresponding to a reflected power fraction of $|\rho|^2=0.01$, introduces an additional loss of $-20\log_{10}|\rho|=20$~dB. At a target depth of 0.50~mm, the resulting echo attenuation therefore increases from 43.1 to 63.1~dB. While tissue propagation and local dielectric contrast determine the echo within the considered plane-wave model, its experimental detectability also depends on antenna coupling, measurement geometry, and receiver characteristics.

These distinct contributions can be observed in tissue reflectometry, where a signal returning from a deeper interface depends both on its dielectric contrast and on propagation through the overlying layers. Muscle-associated configurations, for instance, involve skin and adipose tissue along the path to a deeper boundary. Free-space investigations of porcine tissue have examined muscle-related scattering and associated link-budget considerations~\cite{Prokscha2024Multifaceted}, while measurements on skin phantoms under oblique illumination show the influence of incidence angle and sample orientation~\cite{Zauber2025Angles}. These experimental studies illustrate how the idealized normal-incidence configuration relates to the more complex geometries encountered in practical measurements. In muscle-related reflectometry, changes in the measured signal during contraction may result from variations in dielectric contrast, tissue geometry, and propagation conditions. The electrophysiological and mechanical reference measurements introduced in Section~\ref{sec:free-space_v1}-\ref{sec:muscle} provide complementary information for investigating these contributions and relating the EM response to the underlying physiological activity. Related considerations apply to skin reflectometry, where differences in the reflected THz response have been observed between normal skin and basal cell carcinoma~\cite{Woodward2002THzSkin}. While free-space reflectometry probes the tissue through a propagating EM field, integrated near-field sensors exploit localized field interactions to resolve dielectric properties at much smaller spatial scales~\cite{Sadkaoui2026Imager}. A silicon-based THz sensor array illustrates this principle and the trade-offs of field confinement.

\subsection{Silicon THz Near-Field Sensor Arrays for Biosensing}
\label{sec:nf_sensor}

\begin{figure*}[!tb]
\centering
\includegraphics[width=0.90\textwidth]{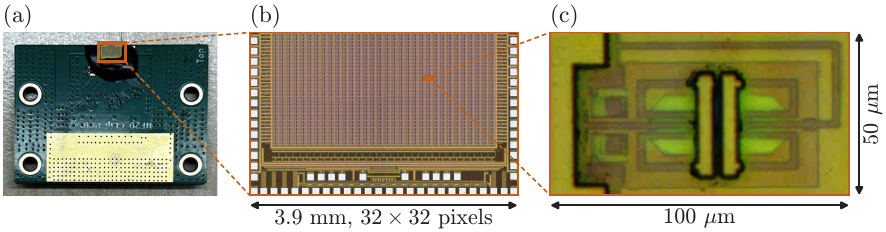}
\caption{THz near-field sensor array, from module to pixel. (a) Sensor
printed circuit board (PCB) with the epoxy-encapsulated chip; only the sensing area is exposed.
(b) Micrograph of the $3.9\times\SI{2.4}{\milli\meter\squared}$ chip with
the $32\times32$-pixel array. (c) Single
\SI{100}{\micro\meter}$\times$\SI{50}{\micro\meter} pixel with the
sensing strips of the SRR in the top metal layer.}
\label{fig:nf_sensor}
\end{figure*}

Two physical constraints motivate localized THz sensing. Water-rich media attenuate strongly, so that the forward
path to 0.5~mm in the Pickwell model introduces about 22~dB of attenuation near 300~GHz. Moreover, a
conventional diffraction-limited free-space system has a spatial resolution on the order of half a
wavelength, i.e., about \SI{0.5}{\milli\meter} at \SI{300}{\giga\hertz}. The cellular structures that govern the effective permittivity are, however, one to two orders of magnitude smaller. Near-field sensing
addresses both constraints by placing the specimen directly on the sensing
element. The evanescent field interacts predominantly with a thin layer above the sensor, avoiding a macroscopic propagation path through tissue. The lateral resolution is governed by the confined field and the sensing structure rather than by the free-space wavelength. The measured quantity is the local permittivity introduced above, weighted by the confined
field. This same confinement makes the response sensitive to any separation between the specimen and the
sensor, including a protective coating. The following sensor architecture and experiments quantify this trade-off.

\subsubsection{Sensor Architecture and Performance}
\label{sec:nf_arch}
Fig.~\ref{fig:nf_sensor} shows a fully integrated $32\times32$-pixel
near-field imager in a \SI{130}{\nano\meter} silicon-germanium (SiGe) bipolar complementary metal-oxide-semiconductor (BiCMOS) technology with
$f_T/f_\mathrm{max}=350/450$~GHz~\cite{Sadkaoui2026Imager,Sadkaoui2025EuMIC,Sadkaoui2026IJMWT}. Each pixel contains a free-running oscillator at about
\SI{334}{\giga\hertz}, an split-ring resonator (SRR) with a resonance near \SI{327}{\giga\hertz}, and a heterojunction bipolar transistor (HBT) power detector. These three components
are stacked vertically in the back-end-of-line, which gives a pixel pitch
of \SI{100}{\micro\meter}$\times$\SI{50}{\micro\meter}, i.e.,
200~pixels/mm$^2$~\cite{Sadkaoui2026IJMWT}. Only the sensing strips of
the SRR in the top metal layer face the material under test (MUT), while
a grounded metal plane shields the oscillator. A dielectric MUT in the
evanescent field detunes and loads the resonator and changes the power
delivered to the detector. Each pixel therefore converts the local
permittivity into a direct-current (DC) voltage, without an external THz source or
optics. Full-wave simulations show that the pixel response decays
exponentially with the MUT--sensor distance, with permittivity-dependent
decay lengths of only 0.3 to \SI{0.6}{\micro\meter}, and that
inter-pixel coupling remains below
\SI{-37}{\decibel}~\cite{Sadkaoui2026Imager}. The measured lateral
resolution is 13 to \SI{15}{\micro\meter}~\cite{Sadkaoui2025EuMIC}.

The $3.9\times\SI{2.4}{\milli\meter\squared}$ chip reads all 1024 pixels
in rolling-shutter mode at up to 40~frames/s and consumes
\SI{280}{\milli\watt}. The resulting surface temperature of about
\SI{35}{\celsius} allows liquids and soft tissue to be placed directly
on the chip without active cooling~\cite{Sadkaoui2026Imager,Sadkaoui2026IJMWT}.
To enable quantitative imaging, calibration with liquids of known permittivity also corrects
the temperature dependence of the pixels and maps the detector output to
the real part of the permittivity. It yields a noise-equivalent
permittivity change of 0.09 to 0.19 and an accuracy of 0.11 relative to
reference measurements, and it was applied to image coagulated chicken
breast and dielectric phantoms~\cite{Sadkaoui2026Imager}. Earlier
measurements with the same array distinguished lean muscle and fat in
heterogeneous meat samples~\cite{Sadkaoui2025IRMMW}. The design builds on earlier silicon THz near-field sensors and arrays at
0.55~THz~\cite{Hillger2019Silicon,Grzyb2016NearField,Grzyb2017Superresolution,Hillger2018SoC,Du2025EdgeProbe} and on related work on silicon THz detectors and THz 3-D imaging~\cite{Sadkaoui2026FinFET,Sadkaoui2024LightField}.

\begin{figure*}[!tb]
\centering
\includegraphics[width=0.75\textwidth]{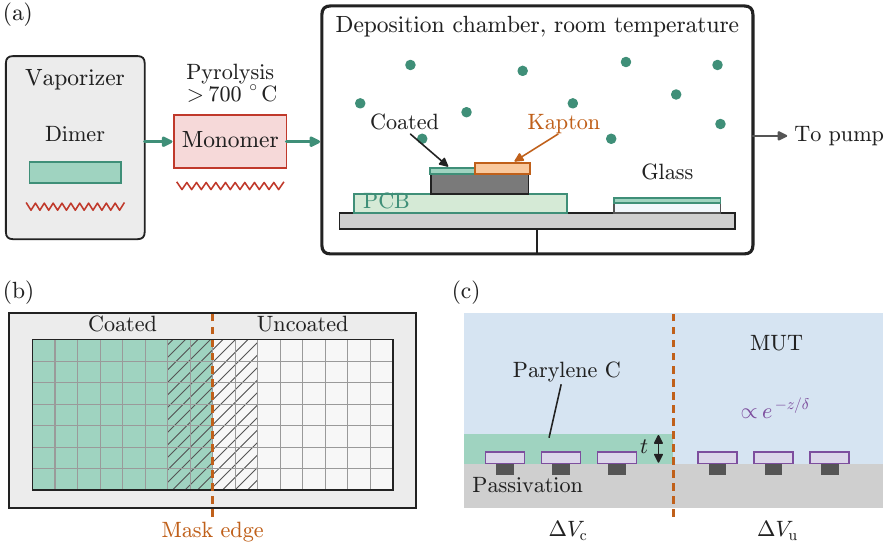}
\caption{Parylene~C coating of the sensor chips. (a) Chemical vapor
deposition with the chip half-masked by Kapton tape. (b) Top view of the
$32\times32$-pixel array with coated half, uncoated reference half, and
mask edge; hatched columns are excluded from the evaluation. (c) Cross-section at the mask edge with the parylene film of
thickness $t$ and the decaying near field above the SRR strips.}
\label{fig:nf_coating}
\end{figure*}

\subsubsection{Encapsulation Requirements in Biological Environments}
\label{sec:nf_encaps}
For measurements on liquids and tissue, the bond wires and the chip
periphery are encapsulated in epoxy, and only the sensing area remains
exposed~\cite{Sadkaoui2026Imager}. The specimen is then in direct
contact with the standard back-end-of-line passivation, which was
designed for packaged integrated circuits rather than for biological media. This is sufficient for short measurements on liquids, but prolonged operation in biological environments places additional demands on the surface. Serum-containing culture media at \SI{37}{\celsius}, a locally heated sensing surface, biased metallization underneath, and repeated cleaning with solvents and disinfectants for chip reuse all stress the passivation chemically, thermo-mechanically, and electrochemically. Long-term stability therefore requires an additional encapsulation layer that isolates the specimen from the on-chip metallization. Such a layer must be chemically inert, free of defects, and
biocompatible, and it must follow the topography of the chip.
Parylene~C meets these requirements. It is deposited at room
temperature as a conformal film, it is an established encapsulation
for implants and biomedical microelectromechanical systems (bio-MEMS),
and it is classified as United States Pharmacopeia (USP) Class~VI
biocompatible~\cite{Hassler2011Polymers,GoldaCepa2020Parylene,OrtigozaDiaz2018Parylene}.
The coating, however, also separates the specimen from the sensor. The
simulated decay lengths of 0.3 to \SI{0.6}{\micro\meter} are shorter
than typical encapsulation thicknesses of several micrometers, and the
parylene itself ($\varepsilon_r\approx2.6$) loads the resonator. The
coating thickness therefore sets a direct trade-off between protection
and sensitivity. To quantify it, measurements are performed on
functional sensor chips.

\subsubsection{Parylene~C Coating Procedure}
\label{sec:nf_coating}
Parylene~C is deposited by chemical vapor deposition in the Gorham
process~\cite{Gorham1966Parylene}, as sketched in
Fig.~\ref{fig:nf_coating}(a). The dimer powder is sublimated in a
vaporizer and cleaved into reactive monomers in a pyrolysis zone above
\SI{700}{\celsius}. The monomers diffuse into the deposition chamber at
room temperature, where they adsorb on all surfaces and polymerize into
a conformal film. Seven functional sensor chips, wire-bonded
on their PCBs, were coated in separate runs of a Diener electronic
parylene system. The film thickness was set by the dimer mass, from 0.8
to \SI{7.2}{\gram}, for nominal thicknesses of 1 to
\SI{7}{\micro\meter} in steps of \SI{1}{\micro\meter}, and the sample
plate rotated during deposition for uniform coverage. A glass slide was
co-coated in every run as a thickness witness.

To provide a reference on each chip, one half of the sensing area was covered with Kapton
tape, which was removed after deposition (Fig.~\ref{fig:nf_coating}(b)).
Each chip consequently has its own uncoated reference, measured under
identical conditions of bias, temperature, and specimen. The ratio of the
responses of the coated and the uncoated half to the same MUT defines the
sensitivity retention
\begin{equation}
\eta(t)=\frac{\Delta V_\mathrm{c}}{\Delta V_\mathrm{u}},
\label{eq:nf_eta}
\end{equation}
where $\Delta V_\mathrm{c}$ and $\Delta V_\mathrm{u}$ are the median
changes of the pixel output from air to the MUT on the coated and the
uncoated half, respectively, and $t$ is the parylene thickness. Because
both halves share the same chip, $\eta$ is largely free of chip-to-chip
variations in oscillator power and detector responsivity. Fig.~\ref{fig:nf_coating}(c) illustrates the underlying mechanism: on the
coated half, the parylene fills the region of the strongest near field,
so that the MUT interacts only with the weaker field above the film.

\begin{figure*}[!t]
\centering
\begin{subfigure}[t]{0.48\textwidth}
    \centering
    \includegraphics[width=\linewidth]{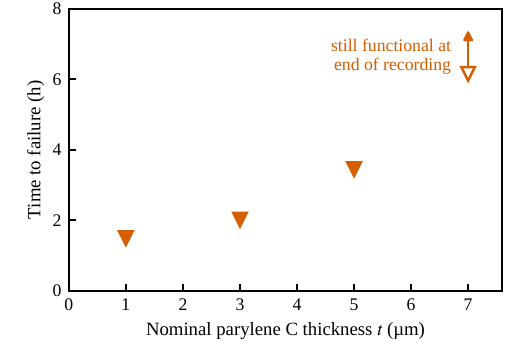}
    \caption{Time to failure.}
    \label{fig:nf_lifetime}
\end{subfigure}\hfill
\begin{subfigure}[t]{0.48\textwidth}
    \centering
    \includegraphics[width=\linewidth]{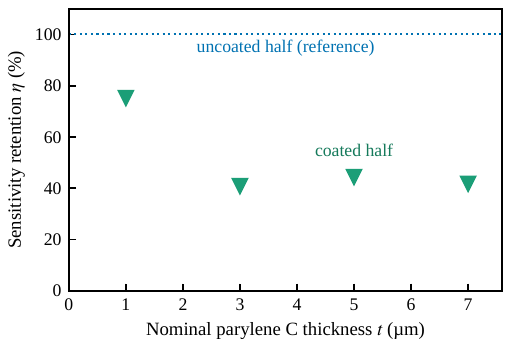}
    \caption{Sensitivity retention.}
    \label{fig:nf_retention}
\end{subfigure}
\caption{Influence of nominal parylene~C thickness on sensor lifetime and sensitivity in a mixture of citric acid and phosphate-buffered saline (PBS), with one chip per thickness. (a) Time to failure. The arrow marks a lower bound because the \SI{7}{\micro\meter} chip remained functional at the end of the \SI{6.15}{\hour} recording. (b) Sensitivity retention $\eta$ as defined in Eq.~(\ref{eq:nf_eta}), with the uncoated half of each chip serving as the 100\,\% reference.}
\label{fig:nf_results}
\end{figure*}

\subsubsection{Lifetime and Sensitivity Retention}
\label{sec:nf_results}
The coated chips were operated in a liquid until they failed. In preliminary tests with isopropanol (IPA), a chip was still
functional after more than \SI{32}{\hour}. A mixture of citric acid and phosphate-buffered saline (PBS) was therefore used as a more
aggressive medium. Each chip was recorded in air for 500~frames and then continuously in the liquid. The retention $\eta$ is evaluated with Eq.~(\ref{eq:nf_eta}) from 3 to 10~minutes after immersion. A pixel counts as functional
while it delivers 50\,\% to 200\,\% of its initial response. The time to failure is reached when fewer
than half of the pixels are functional, based on a 5-minute running median. Fig.~\ref{fig:nf_results}\subref{fig:nf_lifetime} shows that the time to failure increases with the coating thickness, from \SI{1.5}{\hour} at
\SI{1}{\micro\meter} to 2.0 and \SI{3.5}{\hour} at 3 and \SI{5}{\micro\meter}. The \SI{7}{\micro\meter} chip was still functional
after \SI{6.15}{\hour}. 
The retention in Fig.~\ref{fig:nf_results}\subref{fig:nf_retention} is 75\,\% at \SI{1}{\micro\meter} and drops to 41\,\% at
\SI{3}{\micro\meter}. It then stays nearly constant, with 44\,\% and 42\,\% at 5 and \SI{7}{\micro\meter}.
Next to the mask edge, the \SI{1}{\micro\meter} chip retains 87\,\%.
Most of the sensitivity is thus lost within the first micrometers, as expected from the short decay length of the dominant near field.
The remaining response indicates field components that extend further from the surface. The two results define the choice of the coating. For measurements of up to about \SI{1.5}{\hour} in this medium, a
\SI{1}{\micro\meter} film preserves the highest sensitivity. Longer measurements require a thicker film and a retention of about
40\,\% has to be accepted. Between 3 and \SI{7}{\micro\meter}, the lifetime at least triples while $\eta$ hardly changes,
so that \SI{7}{\micro\meter} is the best choice among the tested films for long-term operation. The lower response can be corrected by calibrating the coated sensor itself, at the cost of a
noise-equivalent permittivity change increased by about $1/\eta$, i.e., 1.3 at \SI{1}{\micro\meter} and 2.4 at
\SI{7}{\micro\meter}.

\section{In-Body Terahertz Biosensing}
\label{sec:implants}

While the preceding near-field example illustrates the trade-off between sensitivity and protection of the sensing surface, biosensors operating within the body also face constraints imposed by propagation and heat transport through tissue. The attenuation and power-deposition quantities introduced above provide a common framework for examining these additional constraints. Proposed nano- and microscale biosensors flowing in the bloodstream or anchored in tissue aim to detect target biomolecules and report them wirelessly to a wearable or external receiver~\cite{Skos2026}. Plasmonic nanoantennas, for example, can act simultaneously as the biorecognition element and the THz radiator, enabling joint communication and biosensing between a nanonode and a wearable device~\cite{sangwan2022joint}. In this configuration, tissue serves not only as the specimen but also as the propagation channel and the heat sink of the sensing system. Two coupled questions therefore arise: whether sufficient power reaches the receiver and whether the power absorbed along the way remains thermally safe. In-body wireless communication places the emphasis on signal transport through tissue and its interfaces. For an implanted transmitter, dielectric properties and anatomical structure influence propagation toward an external receiver alongside antenna coupling, link geometry, and receiver performance. Passive backscatter devices also rely on a return path, directly connecting their transfer behavior to the distinction between one-way and round-trip attenuation in Fig.~\ref{fig:jmw_v4_depth}~\cite{Skos2026,Simonjan2022}. Beyond the tissue boundaries, clothing and body posture can further influence the propagation path toward an external receiver~\cite{Prokscha2024Fabric,Prokscha2022Fusion,Prokscha2022Postures}. For the communication link, absorption in water-rich media is a dominant constraint. At 1~THz, blood plasma and red blood cells exhibit $\mu_\mathrm{a}\approx225$ and $180~\mathrm{cm^{-1}}$, respectively~\cite{elmaadawy2024photothermal}. With $L_\mathrm{abs}=4.343\,\mu_\mathrm{a}d$, this corresponds to roughly 98~dB per millimeter of plasma. Such absorption strongly constrains inter-device links, with the attainable separation depending on the available link budget.  The same absorption that reduces the signal available at the receiver also links dielectric tissue properties to local power deposition and the resulting thermal response. For peak electric-field phasors, with dielectric and conductive losses included in the effective imaginary permittivity, the time-averaged volumetric heating source is $Q_{\mathrm{EM}}=\tfrac12\omega\varepsilon_0\varepsilon_r''|\mathbf{E}|^2$, where $\varepsilon_0$ denotes vacuum permittivity and $\mathbf{E}$ the local electric field. The cumulative absorbed fraction in Fig.~\ref{fig:jmw_v4_energy} quantifies deposition above the observation plane, while $Q_{\mathrm{EM}}$ describes its spatial distribution. Temperature evolution further depends on thermal conductivity, heat capacity, exposure duration, perfusion where applicable, and thermal boundary conditions, as described by bioheat formulations~\cite{Pennes1948,Wu2015Safety}. This connection underpins thermal dosimetry and exposure assessment. The coupled propagation and thermal questions were addressed with a COMSOL model combining the diffusion approximation of the radiative transfer equation with the bioheat equation. Each implant was represented by a Gaussian-beam source, using literature-based optical and thermal properties for each tissue~\cite{elmaadawy2024photothermal,elmaadawy2024unveiling,elmaadawy2025potential}.

\textit{Implant-to-implant networks in blood and skin:} For a single biosensor in a 0.2~mm vessel beneath a 1~mm dermis and a 0.1~mm epidermis, the modeled temperature rise increased with transmit power despite perfusion. For the modeled criterion of a $1~^\circ$C rise over 10~min of operation, the transmit power was required to remain below $-38$~dBm (about $1~\mathrm{mW/mm^2}$ peak power density), at which approximately 27~dB was lost before the signal reached the epidermal surface~\cite{elmaadawy2024photothermal}. When multiple biosensors share a vessel, their thermal contributions superimpose. Reducing each transmitter to $-48$~dBm lowered the surface-received power by 10~dB but reduced heating much more strongly at small inter-sensor spacings, suggesting an advantage for dense, low-power networks in the modeled configuration. A stationary dermal hub can relay these signals to the wearable; with $-48$~dBm per device and 0.4~mm spacing, the peak rise along the vessel remained near $0.5~^\circ$C. The temperature field also extended well beyond the power-density footprint, showing that the thermal and EM footprints of an implant differ.

\textit{Implant-to-external links:} For a leadless pacemaker in the right ventricle operating at 1~THz, a receiver sensitivity of $-155$~dBm required at least 3.16~$\mu$W/mm$^2$, whereas a 1~K limit for 5~s continuous transmission allowed up to $6.8~\mathrm{mW/mm^2}$~\cite{elmaadawy2025potential}. The resulting transmit power density window spans approximately 33~dB. Although the power was absorbed within 0.2~mm, heating reached deeper tissue and blood. Duty cycling widened the margin further: at $5~\mathrm{mW/mm^2}$, a 5~s pulse raised the temperature by 0.65~K, compared with 0.05~K for a 5~ms pulse.

\textit{Organ biomonitoring:} In a rat-liver model, a continuous-wave limit of 50--60~$\mu$W was identified at 1~THz~\cite{elmaadawy2024unveiling}. A 250~ms pulse halved the rise relative to continuous transmission, and Gaussian pulses reduced it by a further 0.1~K relative to rectangular pulses. At 1~THz, the free-space wavelength of 300~$\mu$m considerably exceeds the characteristic hepatocyte size of approximately 10~$\mu$m. Based on this scale separation, steatotic tissue was modeled as an effective medium whose refractive index and $\mu_{\mathrm{a}}$ scale with fat fraction. However, the applicability of this approximation also depends on the tissue microstructure, dielectric contrast, and EM observable of interest. Higher fat content lowers $\mu_\mathrm{a}$ and thus provides a dielectric contrast, and hence a possible change in $\rho$, that could be investigated for disease tracking. Yet the temperature rise increased with fat content because fat reduces heat capacity and thermal conductivity. Consequently, the EM signature and the thermal risk of the same pathology move in opposite directions. These examples illustrate how dielectric properties constrain the available signal, while thermal properties, perfusion, and device density affect the transmit power and duty cycle compatible with the assumed thermal criteria. As current exposure guidance~\cite{ICNIRP2020} addresses external sources up to 300~GHz, tissue-specific photothermal analysis remains essential for designing safe in-body THz biosensing systems.

\section{What Makes Terahertz Acceptable: Psychological Evidence on the Acceptance of Medical Applications}
\label{sec:technology_acceptance}

The preceding examples illustrate the technical opportunities and constraints of biomedical EM systems. Their translation into clinical practice also depends on how prospective users understand and evaluate these technologies. For contactless physiological monitoring, these considerations include privacy and the handling of personal data. For implantable devices, communicating the benefits, limitations, and uncertainties associated with their operation and long-term use is equally important. What makes the public trust a diagnostic technology they can neither see nor understand? Two studies on the acceptance of THz technology address exactly this question. Among other applications, THz promises noninvasive cancer screening and real-time diagnostics~\cite{Gezimati2023Cancer}. However, broad clinical deployment is still pending, as high device costs, limited penetration depth, and a lack of standardization currently impede viable application. It is precisely in this early phase that acceptance is formed, because people evaluate new technologies under uncertainty primarily intuitively and based on feeling~\cite{Slovic2002Affect,Gupta2011Acceptance}. Whether such systems will one day be used is therefore not only a question of technology, but also of the people who are meant to use them. Although THz was practically unknown to participants in a qualitative interview study ($N=17$), their initial reactions were predominantly open. The presented THz-based skin cancer screening, a noninvasive method for the early detection of tissue changes, was explicitly welcomed. Trust relied less on technical understanding than on the credibility of the institutions behind research and regulatory approval. Skepticism was directed less at the technology itself than at the circumstances of its introduction: surveillance, commercial interests, the lack of long-term studies, costs, and the concern that human contact in everyday care would be further displaced~\cite{Goebel2026FacingUnknown}. 

A larger online study ($N=543$) quantified these mechanisms~\cite{GoebelKraemerInPreparation}. An honest, detailed explanation did not make people more accepting right away, but it measurably improved their understanding of the technology. Emotional appeals to benefits or costs only influenced those with little understanding. The ``illusion of explanatory depth'' appeared as well~\cite{Rozenblit2002Depth}: those who received only empty formulations instead of genuine explanations suddenly felt competent without truly understanding. The single explanatory texts did not measurably shift implicit attitudes toward THz in this study. The findings suggest that public attitudes are still forming and that credible communication may be particularly important at this stage. Complementary findings from research on intelligent systems reinforce the importance of context. Beyond technical performance, what matters most is how one's own data are handled, clear accountability in the case of errors, and the ability to retain control~\cite{Wang2025IntelligentCare}. These findings suggest three possible ways to support acceptance. First, honest, understandable explanation builds knowledge and takes the force out of emotional exaggeration, as has also been shown for other radiation technologies~\cite{Vaupotic2025HealthSociety}. Second, trust compensates for missing technical understanding and is directed at the institutions and testing procedures behind a technology~\cite{Liu2022Trust}. What counts is who is speaking for the technology and whether that voice appears independent. Third, openly acknowledging limitations protects against false security. Communicating early and honestly, long before a system reaches practical deployment, is no simple undertaking but precise work: it must create knowledge without illusion, anchor trust where people look for it, and name limitations before others discover them.

\section{Conclusion}
\label{sec:conclusion_outlook}

Across the biomedical applications examined in this tutorial, the physiological question guides the selection of the EM observable and, consequently, the level of physical modeling and experimental validation required for its interpretation. Cellular modeling highlights the influence of microscopic tissue heterogeneity on local field distributions and energy absorption. At the macroscopic scale, the distinction between absorbed power, net forward power, and target-associated returns demonstrates that efficient coupling into tissue does not necessarily result in a detectable signal from deeper tissue regions. The Pickwell skin model at 300~GHz, for example, yields approximately 22~dB of forward attenuation at a depth of 0.50~mm, while the corresponding target-normalized echo attenuation reaches about 43~dB. This distinction illustrates why energy delivery, tissue reflectometry, and localized dielectric sensing impose different requirements on biomedical EM systems. In physiological monitoring, interpreting the measured EM response additionally requires an understanding of the underlying biological processes. Independent measurements of electrical muscle activity and mechanical deformation provide complementary references for investigating the origin of EM signal variations. Broadband and coherent radar measurements at mmWave and THz frequencies further illustrate the roles of signal generation, transmission path, target geometry, and signal processing in motion sensing. Although proof-of-concept studies have demonstrated the detection of cardiac and respiratory motion over large body surfaces, extending radar-based sensing to localized physiological processes, such as muscle contractions, requires further investigation and experimental validation. At considerably smaller spatial scales, silicon-integrated THz near-field sensor arrays enable mapping of local permittivity with a lateral resolution of about \SI{15}{\micro\meter}, without requiring a macroscopic propagation path through tissue. The strong confinement of the sensing field, however, makes the response sensitive to protective coatings. In an acidic stress test of half-coated sensor arrays, a nominal \SI{1}{\micro\meter} parylene~C film retained 75\,\% of the response of the uncoated sensor half, although the chip failed after \SI{1.5}{\hour}. By comparison, the chip with a \SI{7}{\micro\meter} film retained 42\,\% and remained functional at the end of the \SI{6.15}{\hour} recording. These observations illustrate a trade-off between sensitivity and operating time in the tested medium. For sensors operating within the body, the requirements extend beyond the stability and sensitivity of the sensing element, as tissue absorption affects both wireless link performance and local heating. Consequently, realistic propagation and antenna models need to be coupled with descriptions of tissue-specific power deposition and thermal transport. Experimental validation under representative anatomical geometries and operating conditions will be essential for assessing the practical applicability of these systems. Beyond these technical and methodological considerations, the successful translation of biomedical EM technologies into practical applications also depends on their acceptance by prospective users. Findings from technology acceptance research highlight the importance of communicating how these technologies operate, what benefits they offer, and where their limitations lie. Credible and comprehensible communication therefore complements the technical and experimental validation of biomedical systems. Together, rigorous multiscale modeling, independent reference measurements, and transparent reporting of uncertainties establish a foundation for advancing microwave-to-terahertz technologies from proof-of-concept investigations toward clinically relevant applications involving the human body.

\section*{Acknowledgment}
The research work presented in this paper was partially funded by the Deutsche Forschungsgemeinschaft Project-ID 287022738 TRR 196 MARIE for Projects M01, M03, S04, S05, C04, and C08. Additionally, support was received from the Ministry of Culture and Science of the State of North Rhine-Westphalia (MKW NRW) through Project terahertz.NRW. The project ``terahertz.NRW'' was receiving funding from the program ``Netzwerke 2021'', an initiative by the Ministry of Culture and Science of the State of Northrhine Westphalia. The sole responsibility for the content of this publication lies with the authors. The authors also acknowledge financial support from the Open Access Publication Fund of the University of Duisburg-Essen.


\begin{thebibliography}{999}

\bibitem{Lin1975Respiration}
J.~C. Lin, ``Noninvasive microwave measurement of respiration,'' \emph{Proc. IEEE}, vol.~63, no.~10, p.~1530, Oct. 1975, doi: 10.1109/PROC.1975.9992.

\bibitem{Mikhelson2011}
I.~V. Mikhelson, S.~Bakhtiari, T.~W. Elmer II, and A.~V. Sahakian, ``Remote sensing of heart rate and patterns of respiration on a stationary subject using 94-GHz millimeter-wave interferometry,'' \emph{IEEE Trans. Biomed. Eng.}, vol.~58, no.~6, pp.~1671--1677, June 2011, doi: 10.1109/TBME.2011.2111371.

\bibitem{Agarwal2026THzSkin}
A.~Agarwal and E.~Pickwell-MacPherson, ``Past, present and future of in vivo THz skin sensing,'' \emph{J. Phys. Photon.}, vol.~8, no.~1, Art.~no.~011001, Mar. 2026, doi: 10.1088/2515-7647/ae4b7a.

\bibitem{Wang2018SkinPressure}
J.~Wang, R.~I. Stantchev, Q.~Sun, T.-W. Chiu, A.~T. Ahuja, and E.~Pickwell MacPherson, ``THz in vivo measurements: The effects of pressure on skin reflectivity,'' \emph{Biomed. Opt. Express}, vol.~9, no.~12, pp.~6467--6476, Dec. 2018, doi: 10.1364/BOE.9.006467.

\bibitem{Chiao2023Medicine}
J.-C. Chiao \emph{et al.}, ``Applications of microwaves in medicine,'' \emph{IEEE J. Microwaves}, vol.~3, no.~1, pp.~134--169, Jan. 2023, doi: 10.1109/JMW.2022.3223301.

\bibitem{Skos2026}
K.~Skos, H.~Elayan, S.~Elmaadawy, P.~Kulakowski, and J.~M. Jornet, ``Nano-bio systems for intra-body sensing, actuation, and communication in the terahertz band and beyond,'' \emph{IEEE Commun. Surveys Tuts.}, vol.~28, pp.~6354--6383, May 2026, doi: 10.1109/COMST.2026.3694302.

\bibitem{Schwan1957}
H.~P. Schwan, ``Electrical properties of tissue and cell suspensions,'' \emph{Adv. Biol. Med. Phys.}, vol.~5, pp.~147--209, 1957, doi: 10.1016/B978-1-4832-3111-2.50008-0.

\bibitem{Gabriel1996}
S.~Gabriel, R.~W. Lau, and C.~Gabriel, ``The dielectric properties of biological tissues: III. Parametric models for the dielectric spectrum of tissues,'' \emph{Phys. Med. Biol.}, vol.~41, no. 11, pp.~2271--2293, Nov. 1996, doi: 10.1088/0031-9155/41/11/003.

\bibitem{Woodward2002THzSkin}
R.~M. Woodward \emph{et al.}, ``Terahertz pulse imaging in reflection geometry of human skin cancer and skin tissue,'' \emph{Phys. Med. Biol.}, vol.~47, no.~21, pp.~3853--3863, Nov. 2002, doi: 10.1088/0031-9155/47/21/325.

\bibitem{Sun2017THzBiomedical}
Q.~Sun, Y.~He, K.~Liu, S.~Fan, E.~P.~J. Parrott, and E.~Pickwell-MacPherson, ``Recent advances in terahertz technology for biomedical applications,'' \emph{Quant. Imaging Med. Surg.}, vol.~7, no.~3, pp.~345--355, June 2017, doi: 10.21037/qims.2017.06.02.

\bibitem{Hillger2019Silicon}
P.~Hillger, J.~Grzyb, R.~Jain, and U.~R. Pfeiffer, ``Terahertz imaging and sensing applications with silicon-based technologies,'' \emph{IEEE Trans. Terahertz Sci. Technol.}, vol.~9, no.~1, pp.~1--19, Jan. 2019, doi: 10.1109/TTHZ.2018.2884852.

\bibitem{Sadkaoui2026Imager}
H.~Sadkaoui \emph{et al.}, ``A 334-GHz 1024-pixel real-time terahertz near-field imager for quantitative permittivity mapping,'' \emph{IEEE Trans. Terahertz Sci. Technol.}, vol. 16, no. 10, pp. 1155--1167, Oct. 2026, doi: 10.1109/TTHZ.2026.3726676.

\bibitem{Wang2021Skin}
J.~Wang, H.~Lindley-Hatcher, X.~Chen, and E.~Pickwell-MacPherson, ``THz sensing of human skin: A review of skin modeling approaches,'' \emph{Sensors}, vol.~21, no.~11, Art.~no.~3624, May 2021, doi: 10.3390/s21113624.

\bibitem{Jerbic2023Subcellular}
K.~Jerbic, J.~T. Svejda, B.~Sievert, A.~Rennings, J.~Fr\"ohlich, and D.~Erni, ``The importance of subcellular structures to the modeling of biological cells in the context of computational bioelectromagnetics simulations,'' \emph{Bioelectromagnetics}, vol.~44, no.~1--2, pp.~26--46, Jan./Feb. 2023, doi: 10.1002/bem.22436.

\bibitem{Sheikh2023THzMeasurements}
F.~Sheikh \emph{et al.}, ``THz measurements, antennas, and simulations: From the past to the future,'' \emph{IEEE J. Microwaves}, vol.~3, no.~1, pp.~289--304, Jan. 2023, doi: 10.1109/JMW.2022.3216210.

\bibitem{Sacco2024MacroMicro}
G.~Sacco and M.~Zhadobov, ``Physical interactions between millimeter waves and human body: From macro- to micro-scale,'' \emph{IEEE J. Microwaves}, vol.~4, no.~3, pp.~318--328, July 2024, doi: 10.1109/JMW.2024.3407712.

\bibitem{Brekke2019}
I.~J. Brekke, L.~H. Puntervoll, P.~B. Pedersen, J.~Kellett, and M.~Brabrand, ``The value of vital sign trends in predicting and monitoring clinical deterioration: A systematic review,'' \emph{PLoS ONE}, vol.~14, no.~1, Art.~no.~e0210875, Jan. 2019, doi: \nolinkurl{10.1371/journal.pone.0210875}.

\bibitem{Kebe2020}
M.~Kebe, R.~Gadhafi, B.~Mohammad, M.~Sanduleanu, H.~Saleh, and M.~Al-Qutayri, ``Human vital signs detection methods and potential using radars: A review,'' \emph{Sensors}, vol.~20, no.~5, Art.~no.~1454, Mar. 2020, doi: 10.3390/s20051454.

\bibitem{McDuff2023}
D.~McDuff, ``Camera measurement of physiological vital signs,'' \emph{ACM Comput. Surv.}, vol.~55, no.~9, Art.~no.~176, Sept. 2023, doi: 10.1145/3558518.

\bibitem{Elgendi2026}
M.~Elgendi \emph{et al.}, ``Roadmap of remote photoplethysmography from heart rate measurement toward clinical translation,'' \emph{npj Digit. Med.}, vol.~9, Art.~no.~555, May 2026, doi: 10.1038/s41746-026-02715-1.

\bibitem{Tarassenko2014}
L.~Tarassenko, M.~Villarroel, A.~Guazzi, J.~Jorge, D.~A. Clifton, and C.~Pugh, ``Non-contact video-based vital sign monitoring using ambient light and auto-regressive models,'' \emph{Physiol. Meas.}, vol.~35, no.~5, pp.~807--831, May 2014, doi: 10.1088/0967-3334/35/5/807.

\bibitem{Wuerich2024}
C.~Wuerich, ``Non-invasive continuous blood pressure measurement using machine learning,'' Ph.D. dissertation, Univ. Duisburg-Essen, Germany, June 2024, doi: 10.17185/duepublico/81920.

\bibitem{Kobel2024}
S.~N. Kobel \emph{et al.}, ``Influences on rPPG-based spatial blood perfusion maps,'' \emph{Curr. Dir. Biomed. Eng.}, vol.~10, no.~4, pp.~381--384, Dec. 2024, doi: 10.1515/cdbme-2024-2093.

\bibitem{Tauber2025}
S.~Tauber, C.~Wiede, and K.~Seidl, ``Towards detection of perfusion disorders using remote photoplethysmography,'' in \emph{Proc. 38th IEEE Int. Symp. Comput.-Based Med. Syst. (CBMS)}, Madrid, Spain, June 2025, pp.~717--718, doi: 10.1109/CBMS65348.2025.00146.

\bibitem{Prokscha2024Fabric}
A.~Prokscha \emph{et al.}, ``Terahertz insights into fabric look-through,'' in \emph{Proc. German Microw. Conf. (GeMiC)}, Mar. 2024, pp. 241–244, doi: 10.23919/GeMiC59120.2024.10485292.

\bibitem{Rong2022}
Y.~Rong, P.~C. Theofanopoulos, G.~C. Trichopoulos, and D.~W. Bliss, ``A new principle of pulse detection based on terahertz wave plethysmography,'' \emph{Sci. Rep.}, vol.~12, no.~1, Art.~no.~6347, Apr. 2022, doi: 10.1038/s41598-022-09801-w.

\bibitem{Petkie2008}
D.~T. Petkie \emph{et al.}, ``Remote respiration and heart rate monitoring with millimeter-wave/terahertz radars,'' in \emph{Proc. SPIE, Millimetre Wave Terahertz Sensors Technol.}, vol.~7117, Art.~no.~71170I, Sept. 2008 doi: 10.1117/12.800356.

\bibitem{HoogAntink2023}
C.~Hoog Antink \emph{et al.}, ``Estimating thoracic movement with high-sampling rate THz technology,'' \emph{Sensors}, vol.~23, no.~11, Art.~no.~5233, May 2023, doi: 10.3390/s23115233.

\bibitem{Antolinos2020}
E.~Antolinos, F.~Garc\'ia-Rial, C.~Hern\'andez, D.~Montesano, J.~I. Godino-Llorente, and J.~Grajal, ``Cardiopulmonary activity monitoring using millimeter wave radars,'' \emph{Remote Sens.}, vol.~12, no.~14, Art.~no.~2265, July 2020, doi: 10.3390/rs12142265.

\bibitem{Kobel2025}
S.~N. Kobel \emph{et al.}, ``Terahertz remote respiration rate monitoring,'' in \emph{Proc. Int. Conf. Mobile Miniaturized Terahertz Syst. (ICMMTS)}, Dubai, United Arab Emirates, Feb. 2025, pp.~1--5, doi: 10.1109/ICMMTS62835.2025.10926042.

\bibitem{Kobel2026}
S.~N. Kobel, A.~Prokscha, Y.~Zantah, C.~Wiede, T.~Kaiser, and K.~Seidl, ``Multiband reflection-based terahertz sensing for contactless respiration rate estimation,'' in \emph{Proc. Int. Conf. Mobile Miniaturized Terahertz Syst. (ICMMTS)}, Kruger National Park, South Africa, July 2026, pp.~1--4, doi: 10.1109/ICMMTS68132.2026.11733037.

\bibitem{Stockel2023}
P.~Stockel, P.~Wallrath, R.~Herschel, and N.~Pohl, ``Interference free vital sign extraction with radar using a signal fusion approach,'' in \emph{Proc. 20th Eur. Radar Conf. (EuRAD)}, Berlin, Germany, Sept. 2023, pp.~310--313, doi: 10.23919/EuRAD58043.2023.10289569.

\bibitem{Stockel2024}
P.~Stockel, P.~Wallrath, R.~Herschel, and N.~Pohl, ``Detection and monitoring of people in collapsed buildings using a rotating radar on a UAV,'' \emph{IEEE Trans. Radar Syst.}, vol.~2, pp.~13--23, 2024, doi: 10.1109/TRS.2023.3342368.

\bibitem{Stockel2025}
P.~Stockel, P.~Wallrath, S.~Nowok, and M.~A. Gonzalez-Huici, ``Radar-based in-vehicle heart rate estimation with an AI-based validity check,'' in \emph{Proc. 22nd Eur. Radar Conf. (EuRAD)}, Utrecht, The Netherlands, Sept. 2025, pp.~47--50, doi: \nolinkurl{10.23919/EuRAD65285.2025.11234174}.

\bibitem{Falconer2026}
D. Falconer \emph{et al.}, ``Emerging radar-based technologies for cuffless blood pressure monitoring: A systematic review,'' \emph{Lancet Digit. Health}, vol.~8, no.~2, Art.~no.~100936, Feb. 2026, doi: 10.1016/j.landig.2025.100936.

\bibitem{Paterniani2023}
G.~Paterniani \emph{et al.}, ``Radar-based monitoring of vital signs: A tutorial overview,'' \emph{Proc. IEEE}, vol.~111, no.~3, pp.~277--317, Mar. 2023, doi: 10.1109/JPROC.2023.3244362.

\bibitem{Venon2022}
A.~Venon, Y.~Dupuis, P.~Vasseur, and P.~Merriaux, ``Millimeter wave FMCW radars for perception, recognition and localization in automotive applications: A survey,'' \emph{IEEE Trans. Intell. Veh.}, vol.~7, no.~3, pp.~533--555, Sep. 2022, doi: 10.1109/TIV.2022.3167733.

\bibitem{Leitenstorfer2023}
A.~Leitenstorfer \emph{et al.}, ``The 2023 terahertz science and technology roadmap,'' \emph{J. Phys. D: Appl. Phys.}, vol.~56, no.~22, Art.~no.~223001, June 2023, doi: 10.1088/1361-6463/acbe4c.

\bibitem{Li:RadInvSca2005}
H.~J. Li and Y.~W. Kiang, ``Radar and inverse scattering,'' in \emph{The Electrical Engineering Handbook}, Academic Press, 2005, ch.~10, pp.~671--690, doi: 10.1016/B978-012170960-0/50047-5.

\bibitem{Arbabian2013}
A.~Arbabian, S.~Callender, S.~Kang, M.~Rangwala, and A.~M. Niknejad, ``A 94 GHz mm-wave-to-baseband pulsed-radar transceiver with applications in imaging and gesture recognition,'' \emph{IEEE J. Solid-State Circuits}, vol.~48, no.~4, pp.~1055--1071, Apr. 2013, doi: 10.1109/JSSC.2013.2239004.

\bibitem{Thomas2019}
S.~Thomas, C.~Bredendiek, and N.~Pohl, ``A SiGe-based 240-GHz FMCW radar system for high-resolution measurements,'' \emph{IEEE Trans. Microw. Theory Techn.}, vol.~67, no.~11, pp.~4599--4609, Nov. 2019, doi: 10.1109/TMTT.2019.2916851.

\bibitem{Kaname2021}
R.~Kaname, L.~Yi, and T.~Nagatsuma, ``Investigation on 600-GHz-band FMCW photonic radar system for a flexible inspection distance,'' in \emph{Proc. IEEE Asia-Pacific Microw. Conf. (APMC)}, Brisbane, Australia, Nov. 28--Dec. 1  2021, pp.~437--439, doi: 10.1109/APMC52720.2021.9661657.

\bibitem{Liebermeister2021}
L.~Liebermeister \emph{et al.}, ``Optoelectronic frequency-modulated continuous-wave terahertz spectroscopy with 4 THz bandwidth,'' \emph{Nat. Commun.}, vol.~12, Art.~no.~1071, Feb. 2021, doi: 10.1038/s41467-021-21260-x.

\bibitem{Yahng2016}
J.~S. Yahng, C.-S. Park, H.~D. Lee, C.-S. Kim, and D.-S. Yee, ``High-speed frequency-domain terahertz coherence tomography,'' \emph{Opt. Express}, vol.~24, no.~2, pp.~1053--1061, Jan. 2016, doi: 10.1364/OE.24.001053.

\bibitem{Zauber2026}
T.~Zauber \emph{et al.}, ``Local displacement measurements of skin phantom using quasi-monostatic reflection spectroscopy for the frequency range of 50 GHz to 200 GHz,'' submitted for publication to \emph{IEEE Open J. Antennas Propag.}, 2026.

\bibitem{Benitez}
L.~M. Vaca Benitez, M.~Tabie, N.~Will, S.~Schmidt, M.~Jordan, and E.~A. Kirchner, ``Exoskeleton technology in rehabilitation: Towards an EMG-based orthosis system for upper limb neuromotor rehabilitation,'' \emph{J. Robot.}, vol.~2013, no.~1, Art.~no.~610589, Dec. 2013, doi: 10.1155/2013/610589.

\bibitem{Zheng}
Z.~Zheng, Z.~Wu, R.~Zhao, Y.~Ni, X.~Jing, and S.~Gao, ``A review of EMG-, FMG-, and EIT-based biosensors and relevant human--machine interactivities and biomedical applications,'' \emph{Biosensors}, vol.~12, no.~7, Art.~no.~516, July 2022, doi: 10.3390/bios12070516.

\bibitem{Parajuli}
N.~Parajuli \emph{et al.}, ``Real-time EMG based pattern recognition control for hand prostheses: A review on existing methods, challenges and future implementation,'' \emph{Sensors}, vol.~19, no.~20, Art.~no.~4596, Oct. 2019, doi: 10.3390/s19204596.

\bibitem{Farrell}
T.~R. Farrell, ``A comparison of the effects of electrode implantation and targeting on pattern classification accuracy for prosthesis control,'' \emph{IEEE Trans. Biomed. Eng.}, vol.~55, no.~9, pp.~2198--2211, Sept. 2008, doi: 10.1109/TBME.2008.923917.

\bibitem{JarqueBou}
N.~J. Jarque-Bou, J.~L. Sancho-Bru, and M.~Vergara, ``A systematic review of EMG applications for the characterization of forearm and hand muscle activity during activities of daily living: Results, challenges, and open issues,'' \emph{Sensors}, vol.~21, no.~9, Art.~no.~3035, Apr. 2021, doi: 10.3390/s21093035.

\bibitem{Merletti}
R.~Merletti and S.~Muceli, ``Tutorial. Surface EMG detection in space and time: Best practices,'' \emph{J. Electromyogr. Kinesiol.}, vol.~49, Art.~no.~102363, Dec. 2019, doi: 10.1016/j.jelekin.2019.102363.

\bibitem{DeLuca}
C.~J. De Luca, L.~D. Gilmore, M.~Kuznetsov, and S.~H. Roy, ``Filtering the surface EMG signal: Movement artifact and baseline noise contamination,'' \emph{J. Biomech.}, vol.~43, no.~8, pp.~1573--1579, May 2010, doi: 10.1016/j.jbiomech.2010.01.027.

\bibitem{Song}
M.~S. Song, S.~G. Kang, K.~T. Lee, and J.~Kim, ``Wireless, skin-mountable EMG sensor for human-machine interface application,'' \emph{Micromachines}, vol.~10, no.~12, Art.~no.~879, Dec. 2019, doi: 10.3390/mi10120879.

\bibitem{Prokscha2024Multifaceted}
A.~Prokscha, A.~Batra, S.~Santhakumaran, J.~Fabricius, E.~A. Kirchner, and T.~Kaiser, ``Multifaceted free-space tissue sensing up to 100 GHz,'' \emph{IEEE Access}, vol.~12, pp.~107670--107688, Aug. 2024, doi: 10.1109/ACCESS.2024.3439605.

\bibitem{Dash}
S.~Dash, C.~Psomas, I.~Krikidis, I.~F. Akyildiz, and A.~Pitsillides, ``Active control of THz waves in wireless environments using graphene-based RIS,'' \emph{IEEE Trans. Antennas Propag.}, vol.~70, no.~10, pp.~8785--8797, Oct. 2022, doi: 10.1109/TAP.2022.3142272.

\bibitem{Schaberg2025Graphene}
L.~L. Schaberg \emph{et al.}, ``First steps towards a chipless, passive THz-based epidermal electronics concept,'' in \emph{Proc. Int. Conf. Mobile Miniaturized Terahertz Syst. (ICMMTS)},  Dubai, United Arab Emirates, Feb. 2025, pp. 301--303, doi: 10.1109/ICMMTS62835.2025.10925960.

\bibitem{Maiti}
R.~Maiti \emph{et al.}, ``In vivo measurement of skin surface strain and sub-surface layer deformation induced by natural tissue stretching,'' \emph{J. Mech. Behav. Biomed. Mater.}, vol.~62, pp.~556--569, Sept. 2016, doi: 10.1016/j.jmbbm.2016.05.035.

\bibitem{Barbero}
M.~Barbero, R.~Merletti, and A.~Rainoldi, \emph{Atlas of Muscle Innervation Zones: Understanding Surface Electromyography and Its Applications}. Springer, 2012, doi: 10.1007/978-88-470-2463-2.

\bibitem{Campanini}
I.~Campanini, A.~Merlo, C.~Disselhorst-Klug, L.~Mesin, S.~Muceli, and R.~Merletti, ``Fundamental concepts of bipolar and high-density surface EMG understanding and teaching for clinical, occupational, and sport applications: Origin, detection, and main errors,'' \emph{Sensors}, vol.~22, no.~11, Art.~no.~4150, May 2022, doi: 10.3390/s22114150.

\bibitem{Hug}
F.~Hug \emph{et al.}, ``Analysis of motor unit spike trains estimated from high-density surface electromyography is highly reliable across operators,'' \emph{J. Electromyogr. Kinesiol.}, vol.~58, Art.~no.~102548, June 2021, doi: 10.1016/j.jelekin.2021.102548.

\bibitem{Avrillon}
S.~Avrillon, F.~Hug, S.~N. Baker, C.~Gibbs, and D.~Farina, ``Tutorial on MUedit: An open-source software for identifying and analysing the discharge timing of motor units from electromyographic signals,'' \emph{J. Electromyogr. Kinesiol.}, vol.~77, Art.~no.~102886, Aug. 2024, doi: 10.1016/j.jelekin.2024.102886.

\bibitem{Santhakumaran2025EMG}
S.~Santhakumaran, N.~Benson, and E.~A. Kirchner, ``Towards a validation system for a THz graphene-based epidermal electronics system,'' in \emph{Proc. Int. Conf. Mobile Miniaturized Terahertz Syst. (ICMMTS)}, Dubai, United Arab Emirates, Feb. 2025, pp. 1-5, doi: 10.1109/ICMMTS62835.2025.10925981.

\bibitem{Solav1}
D.~Solav, K.~M. Moerman, A.~M. Jaeger, K.~Genovese, and H.~M. Herr, ``MultiDIC: An open-source toolbox for multi-view 3D digital image correlation,'' \emph{IEEE Access}, vol.~6, pp.~30520--30535, June 2018, doi: 10.1109/ACCESS.2018.2843725.

\bibitem{Solav2}
D.~Solav, K.~M. Moerman, A.~M. Jaeger, and H.~M. Herr, ``A framework for measuring the time-varying shape and full-field deformation of residual limbs using 3-D digital image correlation,'' \emph{IEEE Trans. Biomed. Eng.}, vol.~66, no.~10, pp.~2740--2752, Oct. 2019, doi: 10.1109/TBME.2019.2895283.

\bibitem{Santhakumaran2026Camera}
S.~Santhakumaran and E.~A. Kirchner, ``Towards a validation system for terahertz-based muscle activity sensing using multi-view 3D digital image correlation,'' in \emph{Proc. Int. Conf. Mobile Miniaturized Terahertz Syst. (ICMMTS)}, Kruger National Park, South Africa, July 2026, pp.~1--5, doi: 10.1109/ICMMTS68132.2026.11733039.

\bibitem{Chahat2011Skin}
N.~Chahat, M.~Zhadobov, R.~Augustine, and R.~Sauleau, ``Human skin permittivity models for millimetre-wave range,'' \emph{Electron. Lett.}, vol.~47, no.~7, pp.~427--428, Mar. 2011, doi: 10.1049/el.2011.0349.

\bibitem{Alekseev2007Skin}
S.~I. Alekseev and M.~C. Ziskin, ``Human skin permittivity determined by millimeter wave reflection measurements,'' \emph{Bioelectromagnetics}, vol.~28, no.~5, pp.~331--339, July 2007, doi: 10.1002/bem.20308.

\bibitem{Pickwell2004APL}
E.~Pickwell, B.~E. Cole, A.~J. Fitzgerald, V.~P. Wallace, and M.~Pepper, ``Simulation of terahertz pulse propagation in biological systems,'' \emph{Appl. Phys. Lett.}, vol.~84, no.~12, pp.~2190--2192, Mar. 2004, doi: 10.1063/1.1688448.

\bibitem{Christ2025Skin}
A.~Christ \emph{et al.}, ``Human skin model from 15 GHz to 110 GHz,'' \emph{Bioelectromagnetics}, vol.~46, no.~7, Art.~no.~e70025, Oct. 2025, doi: 10.1002/bem.70025.

\bibitem{Ding2024Hydration}
X.~Ding, A.~I. Hernandez-Serrano, J.~J. Young, and E.~Pickwell-MacPherson, ``Variation of skin hydration profile with biophysical factors and lifestyle revealed by in vivo terahertz sensing,'' \emph{Biomed. Opt. Express}, vol.~15, no.~9, pp.~5180--5198, Sept. 2024, doi: 10.1364/BOE.527731.

\bibitem{Mattana2024Cole}
E.~Mattana, M.~B. Lodi, M.~Simone, G.~Mazzarella, and A.~Fanti, ``Cole--Cole model for the dielectric characterization of healthy skin and basal cell carcinoma at THz frequencies,'' \emph{IEEE Open J. Eng. Med. Biol.}, vol.~5, pp.~600--606, Aug. 2024, doi: 10.1109/OJEMB.2024.3438562.

\bibitem{VanMulder2017}
T.~J.~S.~Van Mulder \emph{et al.}, ``High frequency ultrasound to assess skin thickness in healthy adults,'' \emph{Vaccine}, vol.~35, no.~14, pp.~1810--1815, Mar. 2017, doi: 10.1016/j.vaccine.2016.07.039.

\bibitem{KhiaoIn2019}
M.~Khiao In, K.~C. Richardson, A.~Loewa, S.~Hedtrich, S.~Kaessmeyer, and J.~Plendl, ``Histological and functional comparisons of four anatomical regions of porcine skin with human abdominal skin,'' \emph{Anat. Histol. Embryol.}, vol.~48, no.~3, pp.~207--217, May 2019, doi: 10.1111/ahe.12425.

\bibitem{Prokscha2023Artificial}
A.~Prokscha \emph{et al.}, ``A look through artificial human tissues at Ka-band and D-band,'' in \emph{Proc. IEEE Int. Workshop Mobile Terahertz Syst. (IWMTS)}, Bonn, Germany, July 2023, pp. 1--5, doi: 10.1109/IWMTS58186.2023.10207780.

\bibitem{Prokscha2026InversePhantom}
A.~Prokscha \emph{et al.}, ``Robust inverse dielectric design of skin phantoms for implantable wireless link evaluation,'' Nov. 2026, arXiv:2611.32726.

\bibitem{Froehlich2014Multiscale}
J.~Froehlich, S.~Huclova, C.~Beyer, and D.~Erni, ``Accurate multi-scale skin model suitable for determining sensitivity and specificity of changes of skin components,'' in \emph{Computational Biophysics of the Skin}, B.~Querleux, Ed. Singapore: Pan Stanford Publishing, 2014, ch.~12, pp.~353--394.

\bibitem{Ziskin2018TissueModels}
M.~C. Ziskin, S.~I. Alekseev, K.~R. Foster, and Q.~Balzano, ``Tissue models for RF exposure evaluation at frequencies above 6 GHz,'' \emph{Bioelectromagnetics}, vol.~39, no.~3, pp.~173--189, Apr. 2018, doi: 10.1002/bem.22110.

\bibitem{Jerbic2020Limits}
K.~Jerbic, K.~Neumann, J.~T. Svejda, B.~Sievert, A.~Rennings, and D.~Erni, ``Limits of effective material properties in the context of an electromagnetic tissue model,'' \emph{IEEE Access}, vol.~8, pp.~223806--223826, Dec. 2020, doi: 10.1109/ACCESS.2020.3045327.

\bibitem{Jerbic2024Dissertation}
K.~Jerbic, ``Computational multiscale models for microdosimetric investigations of skin tissues under electromagnetic exposure,'' Ph.D. dissertation, Univ. Duisburg-Essen, Duisburg, Germany, 2024, doi: 10.17185/duepublico/81973.

\bibitem{ICNIRP2020}
International Commission on Non-Ionizing Radiation Protection, ``Guidelines for limiting exposure to electromagnetic fields (100 kHz to 300 GHz),'' \emph{Health Phys.}, vol.~118, no.~5, pp.~483--524, May 2020, doi: 10.1097/HP.0000000000001210.

\bibitem{Zauber2025Angles}
T.~Zauber, A.~Prokscha, K.~Kolpatzeck, T.~Kaiser, and A.~Czylwik, ``Scattering measurement for steep incident angles of skin phantoms at millimeter wave frequencies,'' in \emph{Proc. 50th Int. Conf. Infrared, Millimeter, Terahertz Waves (IRMMW-THz)}, Helsinki, Finland, Aug. 2025, doi: 10.1109/IRMMW-THz61557.2025.11319660.

\bibitem{Sadkaoui2025EuMIC}
H.~Sadkaoui \emph{et al.}, ``A 320 GHz $32\times32$ pixel near-field sensor SoC for real-time imaging in 130-nm SiGe BiCMOS,'' in \emph{Proc. 20th Eur. Microw. Integr. Circuits Conf. (EuMIC)}, Sept.2025, pp.~61--64, doi: 10.23919/EuMIC65284.2025.11233996.

\bibitem{Sadkaoui2026IJMWT}
H.~Sadkaoui \emph{et al.}, ``A high-density real-time 1024-pixel terahertz near-field imager in 130-nm SiGe BiCMOS,'' \emph{Int. J. Microw. Wireless Technol.}, pp.~1--15, Aug. 2026, doi: 10.1017/S1759078726103687.

\bibitem{Sadkaoui2025IRMMW}
H.~Sadkaoui \emph{et al.}, ``A fully integrated near-field sensor for permittivity-based imaging,'' in \emph{Proc. 50th Int. Conf. Infrared, Millimeter, Terahertz Waves (IRMMW-THz)}, Helsinki, Finland, Aug. 2025, pp.~1--2, doi: 10.1109/IRMMW-THz61557.2025.11320038.

\bibitem{Grzyb2016NearField}
J.~Grzyb, B.~Heinemann, and U.~R. Pfeiffer, ``A 0.55 THz near-field sensor with a $\mu$m-range lateral resolution fully integrated in 130 nm SiGe BiCMOS,'' \emph{IEEE J. Solid-State Circuits}, vol.~51, no.~12, pp.~3063--3077, Dec. 2016, doi: 10.1109/JSSC.2016.2603992.

\bibitem{Grzyb2017Superresolution}
J.~Grzyb, B.~Heinemann, and U.~R. Pfeiffer, ``Solid-state terahertz superresolution imaging device in 130-nm SiGe BiCMOS technology,'' \emph{IEEE Trans. Microw. Theory Techn.}, vol.~65, no.~11, pp.~4357--4372, Nov. 2017, doi: 10.1109/TMTT.2017.2684120.

\bibitem{Hillger2018SoC}
P.~Hillger \emph{et al.}, ``A 128-pixel system-on-a-chip for real-time super-resolution terahertz near-field imaging,'' \emph{IEEE J. Solid-State Circuits}, vol.~53, no.~12, pp.~3599--3612, Dec. 2018, doi: 10.1109/JSSC.2018.2878817.

\bibitem{Du2025EdgeProbe}
X.~Du, M.~Andree, J.~Grzyb, H.~R\"ucker, and U.~R. Pfeiffer, ``An integrated terahertz near-field edge sensing probe in a 130-nm SiGe technology,'' in \emph{Proc. 55th Eur. Microw. Conf. (EuMC)}, Utrecht, The Netherlands, Sept. 2025, pp.~715--718, doi: 10.23919/EuMC65286.2025.11235090.

\bibitem{Sadkaoui2026FinFET}
H.~Sadkaoui, M.~Andree, T.~Ben Mansour, and U.~R. Pfeiffer, ``A broadband antenna-coupled terahertz power detector in a 12 nm FinFET CMOS technology,'' in \emph{Proc. 21st Eur. Microw. Integr. Circuits Conf. (EuMIC)}, Oct. 2026, pp.~325--328, doi: \nolinkurl{10.23919/EuMIC69231.2026.11748489}.

\bibitem{Sadkaoui2024LightField}
H.~Sadkaoui \emph{et al.}, ``Silicon-based 3-D imaging with terahertz light-field,'' in \emph{Proc. Optica Imaging Congr. (ISA)}, July 2024, Paper IW1D.1, doi: 10.1364/ISA.2024.IW1D.1.

\bibitem{Hassler2011Polymers}
C.~Hassler, T.~Boretius, and T.~Stieglitz, ``Polymers for neural implants,'' \emph{J. Polym. Sci. B, Polym. Phys.}, vol.~49, no.~1, pp.~18--33, Jan. 2011, doi: 10.1002/polb.22169.

\bibitem{GoldaCepa2020Parylene}
M.~Golda-Cepa, K.~Engvall, M.~Hakkarainen, and A.~Kotarba, ``Recent progress on parylene C polymer for biomedical applications: A review,'' \emph{Prog. Org. Coat.}, vol.~140, Art.~no.~105493, Mar. 2020, doi: 10.1016/j.porgcoat.2019.105493.

\bibitem{OrtigozaDiaz2018Parylene}
J.~Ortigoza-Diaz \emph{et al.}, ``Techniques and considerations in the microfabrication of parylene C microelectromechanical systems,'' \emph{Micromachines}, vol.~9, no.~9, Art.~no.~422, Aug. 2018, doi: 10.3390/mi9090422.

\bibitem{Gorham1966Parylene}
W.~F. Gorham, ``A new, general synthetic method for the preparation of linear poly-p-xylylenes,'' \emph{J. Polym. Sci. A-1, Polym. Chem.}, vol.~4, no.~12, pp.~3027--3039, Dec. 1966, doi: 10.1002/pol.1966.150041209.

\bibitem{sangwan2022joint}
A.~Sangwan and J.~M. Jornet, ``Joint communication and bio-sensing with plasmonic nano-systems to prevent the spread of infectious diseases in the Internet of Nano-Bio Things,'' \emph{IEEE J. Sel. Areas Commun.}, vol.~40, no.~11, pp.~3271--3284, Nov. 2022, doi: 10.1109/JSAC.2022.3214288.

\bibitem{Simonjan2022}
J.~Simonjan, B.~D. Unluturk, and I.~F. Akyildiz, ``In-body bionanosensor localization for anomaly detection via inertial positioning and THz backscattering communication,'' \emph{IEEE Trans. Nanobiosci.}, vol.~21, no.~2, pp.~216--225, Apr. 2022, doi: 10.1109/TNB.2021.3123972.

\bibitem{Prokscha2022Fusion}
A.~Prokscha, F.~Sheikh, D.~Lessy, N.~A. Ali, and T.~Kaiser, ``Multidisciplinary data fusion for THz ray-tracing,'' in \emph{Proc. 16th Eur. Conf. Antennas Propag. (EuCAP)}, Madrid, Spain, Mar. 2022, pp.~1--5, doi: 10.23919/EuCAP53622.2022.9769619.

\bibitem{Prokscha2022Postures}
A.~Prokscha, F.~Sheikh, D.~Lessy, and T.~Kaiser, ``Portable device-centric human postures for modeling reliable THz channels,'' in \emph{Proc. 5th IEEE Int. Workshop Mobile Terahertz Syst. (IWMTS)}, Duisburg, Germany, July 2022, pp.~1--5, doi: 10.1109/IWMTS54901.2022.9832444.

\bibitem{elmaadawy2024photothermal}
S.~Elmaadawy and J.~M. Jornet, ``Photothermal effects of implanted terahertz biosensing networks,'' in \emph{Proc. IEEE Global Commun. Conf. (GLOBECOM)}, Dec. 2024, pp.~4866--4871, doi: 10.1109/GLOBECOM52923.2024.10901465.

\bibitem{Pennes1948}
H.~H. Pennes, ``Analysis of tissue and arterial blood temperatures in the resting human forearm,'' \emph{J. Appl. Physiol.}, vol.~1, no.~2, pp.~93--122, Aug. 1948, doi: 10.1152/jappl.1948.1.2.93.

\bibitem{Wu2015Safety}
T.~Wu, T.~S. Rappaport, and C.~M. Collins, ``Safe for generations to come,'' \emph{IEEE Microw. Mag.}, vol.~16, no.~2, pp.~65--84, Mar. 2015, doi: 10.1109/MMM.2014.2377587.

\bibitem{elmaadawy2024unveiling}
S.~Elmaadawy and J.~M. Jornet, ``Unveiling the potential of terahertz technology for non-invasive biomonitoring of liver tissue,'' in \emph{Proc. IEEE Int. Conf. E-health Netw., Appl. Services (HealthCom)}, Nov. 2024, pp.~1--6, doi: 10.1109/HealthCom60970.2024.10880775.

\bibitem{elmaadawy2025potential}
S.~Elmaadawy, I.~Chan, and J.~M. Jornet, ``The potential of terahertz technology to revolutionize cardiac healthcare,'' in \emph{Proc. Int. Conf. Mobile Miniaturized Terahertz Syst. (ICMMTS)}, Feb. 2025, pp.~279--283, doi: 10.1109/ICMMTS62835.2025.10925974.

\bibitem{Gezimati2023Cancer}
M.~Gezimati and G.~Singh, ``Advances in terahertz technology for cancer detection applications,'' \emph{Opt. Quantum Electron.}, vol.~55, no.~2, Art.~no.~151, Feb. 2023, doi: 10.1007/s11082-022-04340-0.

\bibitem{Slovic2002Affect}
P.~Slovic, M.~Finucane, E.~Peters, and D.~G. MacGregor, ``Rational actors or rational fools: Implications of the affect heuristic for behavioral economics,'' \emph{J. Socio-Economics}, vol.~31, no.~4, pp.~329--342, 2002, doi: 10.1016/S1053-5357(02)00174-9.

\bibitem{Gupta2011Acceptance}
N.~Gupta, A.~R.~H. Fischer, and L.~J. Frewer, ``Socio-psychological determinants of public acceptance of technologies: A review,'' \emph{Public Understand. Sci.}, vol.~21, no.~7, pp.~782--795, Oct. 2012, doi: 10.1177/0963662510392485.

\bibitem{Goebel2026FacingUnknown}
G.~K. Goebel and N.~C. Kr\"amer, ``Facing the unknown: A qualitative interview study on perceptions of emerging technologies,'' PsyArXiv, preprint, Feb. 2026, doi: 10.31234/osf.io/ra7bc\_v1.

\bibitem{GoebelKraemerInPreparation}
G.~K. Goebel and N.~C. Kr\"amer, ``Illuminating the black box: How transparency overrides emotional framing in technology acceptance,'' unpublished.

\bibitem{Rozenblit2002Depth}
L.~Rozenblit and F.~Keil, ``The misunderstood limits of folk science: An illusion of explanatory depth,'' \emph{Cogn. Sci.}, vol.~26, no.~5, pp.~521--562, Sept. 2002, doi: 10.1207/s15516709cog2605\_1.

\bibitem{Wang2025IntelligentCare}
Z.~Wang, Y.~Wang, Y.~Zeng, J.~Su, and Z.~Li, ``An investigation into the acceptance of intelligent care systems: An extended technology acceptance model (TAM),'' \emph{Sci. Rep.}, vol.~15, no.~1, Art.~no.~17912, May 2025, doi: 10.1038/s41598-025-02746-w.

\bibitem{Vaupotic2025HealthSociety}
N.~Vaupoti\v{c} \emph{et al.}, ``5G technology, health and society: Misconceptions, blind spots and insights from experts, non-experts, and self-identified electrosensitive individuals,'' \emph{J. Risk Res.}, vol.~28, no.~5, pp.~446--470, June 2025, doi: 10.1080/13669877.2025.2512074.

\bibitem{Liu2022Trust}
K.~Liu and D.~Tao, ``The roles of trust, personalization, loss of privacy, and anthropomorphism in public acceptance of smart healthcare services,'' \emph{Comput. Human Behav.}, vol.~127, Art.~no.~107026, Feb. 2022, doi: 10.1016/j.chb.2021.107026.

\end{thebibliography}
\end{document}